\documentclass[aps,prd,reprint,superscriptaddress,nofootinbib]{revtex4-2}
\usepackage[T1]{fontenc}
\usepackage{lmodern}
\usepackage{amsmath,amssymb}
\usepackage{graphicx}
\usepackage{xcolor}
\usepackage{amsthm}
\usepackage{tikz}
\usetikzlibrary{decorations.markings,arrows.meta,calc,positioning,decorations.pathreplacing}
\usepackage{pgfplots}
\pgfplotsset{compat=1.16}
\usepackage[colorlinks=true,linkcolor=blue!60!black,citecolor=blue!60!black,urlcolor=blue!60!black]{hyperref}
\definecolor{cblue}{RGB}{31,100,170}
\definecolor{cred}{RGB}{200,40,40}
\definecolor{corange}{RGB}{230,120,20}
\definecolor{cgreen}{RGB}{40,140,70}
\definecolor{cgray}{RGB}{110,110,110}

\newcommand{\Qp}{\mathbb{Q}_p}
\newcommand{\Zp}{\mathbb{Z}_p}
\newcommand{\Fp}{\mathbb{F}_p}
\newcommand{\Gp}{\Gamma_p}
\newcommand{\Tr}{\operatorname{Tr}}

\begin{document}

\title{Towards $p$-adic supersymmetric gauge theories}

\author{Ilmar Gahramanov}
\email{ilmar.gahramanov@bogazici.edu.tr}
\affiliation{Department of Physics, Bo\u{g}azi\c{c}i University, 34342 Istanbul, T\"urkiye}
\affiliation{Center for Mathematics and its Applications, Khazar University, AZ1096 Baku, Azerbaijan}
\author{Firdevs Karaku\c{s}}
\email{firdevs.karakus@std.bogazici.edu.tr}
\affiliation{Department of Physics, Bo\u{g}azi\c{c}i University, 34342 Istanbul, T\"urkiye}
\affiliation{Department of Mathematics, Bo\u{g}azi\c{c}i University, 34342 Istanbul, T\"urkiye}

\begin{abstract}
We propose a $p$-adic analogue of the two-sphere partition function, in which the Coulomb branch is the unitary dual of $\Qp^\times$. Localization of an $\mathcal N=4$ chiral multiplet on a circle of length $\ln p$ at refinement $\mathfrak y=\sqrt p$ gives the Tate gamma function as its one-loop determinant, and the ramified sectors follow from Mellin inversion of a Landau-Ginzburg kernel. The ramified characters of $\Qp^\times$ play the role of flux sectors, and the unit part of the Fayet-Iliopoulos parameter plays the role of the theta angle. For abelian theories we compute the partition function exactly. It has two Higgs phases without vortex corrections, separated by a wall on whose generic part it equals the reduced Jeffrey-Kirwan residue. Near the singular point it has an exact two-term expansion, with a logarithm at the balanced value of the masses but without monodromy. For two flavors its value at the singular point equals a Wess-Zumino partition function, which gives a supersymmetric interpretation of a non-Archimedean Barnes identity.
\end{abstract}

\maketitle

\section{Introduction}

In recent years, there has been significant progress in the study of supersymmetric gauge theories, thanks to the use of the localization technique \cite{Pestun:2007rz}. In many cases the path integral reduces to a finite-dimensional integral, and supersymmetric dualities lead to complicated integral identities. Such identities have been found in diverse dimensions, and they have been interpreted as pentagon identities and star-triangle relations, see e.g.\ \cite{Gahramanov:2013rda,Gahramanov:2014ona,Gahramanov:2015cva,Gahramanov:2016wxi,Gahramanov:2016ilb,Bozkurt:2018xno,Bozkurt:2020gyy,Eren:2019ibl} and references therein, and \cite{Gahramanov:2015tta,Gahramanov:2022qge} for reviews.

The first applications of $p$-adic numbers in physics appeared about forty years ago in the context of $p$-adic strings \cite{Volovich:1987nq,Freund:1987kt,Freund:1987ck,Brekke:1987ptq}, see \cite{Vladimirov:1994wi,Brekke:1993gf,Dragovich:2009hd} for reviews. More recently, $p$-adic methods were applied in holography \cite{Gubser:2016guj,Jepsen:2018dqp}, in melonic field theories \cite{Gubser:2017qed} and in enumerative geometry \cite{Groechenig:2017mirror,Carocci:2021ari}. Garoufalidis and Kashaev constructed quantum dilogarithms over local fields together with the corresponding pentagon identities \cite{Garoufalidis:2023dhd}, and state integrals on ideal triangulations built from a $p$-adic pentagon identity were studied in \cite{Gahramanov:2026stateint}. A unitary Yang-Baxter operator constructed from the $p$-adic star-triangle relation for power-law Boltzmann weights was obtained in \cite{Gahramanov:2026yb}. Supersymmetry over the $p$-adic numbers also has a long history. Vladimirov and Volovich developed superanalysis over $\Qp$ \cite{Vladimirov:1984osz,Vladimirov:1984superanalysis2}, Aref'eva, Dragovich and Volovich introduced $p$-adic superstrings \cite{Arefeva:1988qi}, and $p$-adic superspaces were studied by Schwarz and Shapiro \cite{Schwarz:2008zzb}. More recently, a supersymmetric worldsheet action over $\Qp$ was proposed in \cite{Garcia-Compean:2022pjw}. However, as far as we know, supersymmetric gauge theories over the $p$-adic numbers and the corresponding localization computations have not been studied. It is natural to ask whether supersymmetric gauge theories and their dualities have $p$-adic counterparts. Namely, can one find gauge theories whose partition functions are integrals over $\Qp$, and do dual theories, which flow to the same infrared fixed point, have equal partition functions also in this setting?

Our starting point is the familiar observation that supersymmetric dualities can give a physical interpretation to known hypergeometric identities. A similar relation emerges here between supersymmetric partition functions and harmonic analysis over local fields. For two flavors, the local Barnes identity studied by Li and Zhu \cite{Li:1983Barnes,Zhu:2019local} equates the partition function of our $U(1)$ model at $x=1$ to that of a Wess-Zumino model. This equality alone does not establish an infrared duality. Varying $x$ reveals the arithmetic structure of the phases for any number of flavors. The sign of $v_p(x)$ distinguishes the two Higgs regions, with the wall at $v_p(x)=0$. On the wall, the ramified characters play the role of flux sectors, and their conductors determine how the partition function changes as the theta angle approaches $1$. In this way the arithmetic of $\Qp^\times$ governs the phase structure of the model.

\subsection{Differences from ordinary gauge theories}

There is also another motivation. Exact results for supersymmetric gauge theories rest on a few structures. The Coulomb branch is noncompact, the topological sectors are labeled by integer fluxes, and the vortex corrections encode enumerative invariants. The space of parameters is a complex manifold, the phases are connected by analytic continuation around its singular points \cite{Witten:1993yc}, and the mirror description is based on the exponential map \cite{Hori:2000kt}. Over $\Qp$ each of these structures changes in an essential way, and this makes the $p$-adic case interesting in its own right, and not only as a source of new integral identities. The naive dictionary between the two cases, such as the replacement of $\mathbb{C}^\times$ by $\Qp^\times$, is collected in Table~\ref{tab:fields}. Here we list the consequences of this dictionary which, in our opinion, are the most important ones. We will meet all of them in this paper.
\begin{itemize}
\item Partition functions are rational functions. Integrals of locally constant functions over $\Qp$ reduce to geometric series, and by the results of Igusa and Denef they are rational functions \cite{Igusa:2000local,Denef:1991report}. Thus supersymmetry is not needed to make the integrals computable, but it selects the integrands. The fermions turn the local $L$-factor of the bosons into the Tate gamma function, and dualities become identities between rational functions, which can be checked by exact arithmetic.
\item The Coulomb branch is compact, but the singular point survives. Over $\Qp$ the noncompact direction of the Coulomb branch becomes a circle, and its role is taken over by an infinite tower of flux sectors. Near the singular point $x=1$ the escaping Coulomb vacuum climbs this tower, and one recovers the singular exponent of the complex case, see Section~\ref{sec:coulombgas}.
\item Flux sectors are not labeled by integers. The theta angle takes values in the profinite group $\Zp^\times$, and the flux sectors are its characters, graded by the conductor $p^f$ instead of an integer. This grading has an arithmetic meaning. By local class field theory, the sectors of level one correspond to tame ramification and those of higher level to wild ramification \cite{Serre:1979local}, which has no counterpart over $\mathbb{C}$.
\item Abelian theories have no vortex corrections. Since the additive character of $\Qp$ is locally constant, stationary phase is exact and the Tate gamma function has a single pole in each period. As a result, the vortex corrections, which over $\mathbb{C}$ encode enumerative invariants \cite{Morrison:1994fr}, are absent, much as non-Archimedean amoebas are exactly tropical \cite{Einsiedler:2006amoebas}. For $U(2)$ the vortex series is truncated after the first level.
\item The phases are not connected. Over $\Qp$ the unit sphere $|x|_p=1$ is open and closed, so that the wall between the two Higgs phases is a phase of its own, and there are no loops around $x=1$, hence no monodromy. Nevertheless, at the balanced value of the masses the partition function contains a logarithm of $|1-x|_p$. In this sense the ramification of the flux sectors plays the role of the monodromy.
\item There is no exponential map, and there are two different $p$-adic versions of mirror symmetry. The Landau-Ginzburg mirror of Hori and Vafa uses logarithmic variables \cite{Hori:2000kt}, while over $\Qp$ the mirror fields live on $\Qp^\times$ itself and the integrals are complex-valued. In the arithmetic approach to mirror symmetry, on the other hand, the periods themselves are $p$-adic numbers \cite{Candelas:2000fq,Candelas:2004sk,Candelas:2021tqt,Beukers:2023cbi}. The relation between the two approaches is an open question.\footnote{A similar phenomenon occurs for $p$-adic strings. A $p$-adic formulation can be developed starting either from the Koba-Nielsen representation \cite{Koba:1969rw} or from the Bardakci-Ruegg representation \cite{Bardakci:1968rse} of the string amplitude. In the ordinary case both representations describe the same theory, while their $p$-adic counterparts give rise to distinct theories. Moreover, as was shown by Hlousek and Spector \cite{Hlousek:1988bb,Hlousek:1988vu}, each representation admits more than one $p$-adic generalization.}
\end{itemize}

\subsection{Overview}

In this paper we take first steps towards answering the questions raised above. We first discuss what one may mean by supersymmetry over $\Qp$. There are three possibilities, namely the fields, spacetime, or the gauge sector can be $p$-adic, and we argue in Section~\ref{sec:susyQp} that the last one is the natural framework for $p$-adic dualities. For simplicity, we mainly concentrate on $U(1)$ gauge theories. Our main results are summarized in the last section.

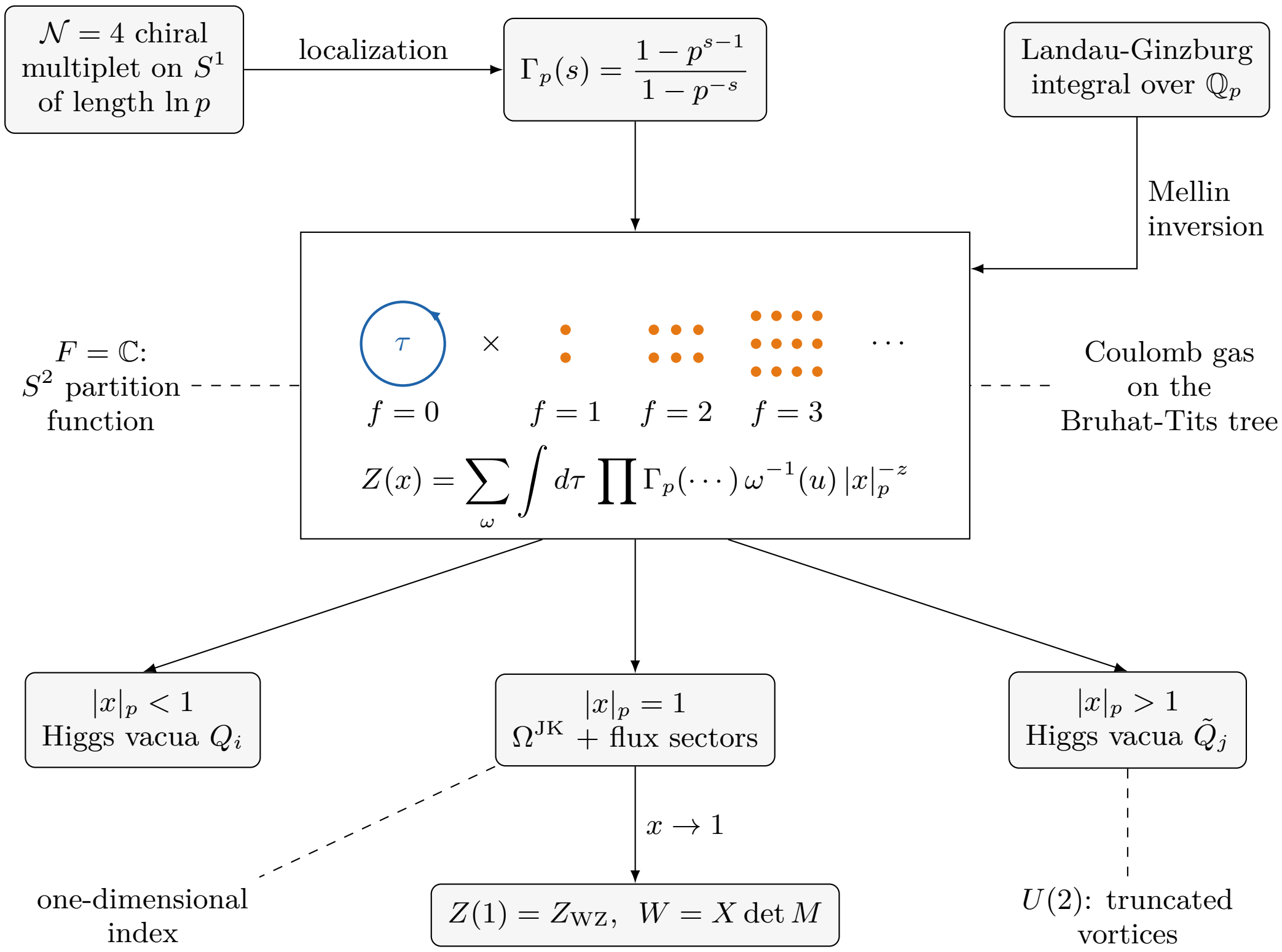
\begin{figure*}[t]
\centering
\begin{tikzpicture}[>=latex,
  b/.style={draw,rounded corners=3pt,fill=cgray!6,align=center,inner sep=5pt},
  rel/.style={align=center,font=\small}]
\node[b] (chiral) at (-5.5,0) {$\mathcal N=4$ chiral\\ multiplet on $S^1$\\ of length $\ln p$};
\node[b] (gamma) at (0,0) {$\Gp(s)=\dfrac{1-p^{s-1}}{1-p^{-s}}$};
\node[b] (LG) at (5.4,0) {Landau-Ginzburg\\ integral over $\Qp$};
\draw[->] (chiral) -- node[above]{\small localization} (gamma);
\node[draw,minimum width=72mm,minimum height=33mm] (CB) at (0,-3.4) {};
\draw[thick,cblue] (-2.5,-2.95) circle (0.45);
\draw[->,cblue] (-2.05,-2.95) arc (0:55:0.45);
\node[cblue] at (-2.5,-2.95) {$\tau$};
\node at (-2.5,-3.7) {\small $f=0$};
\node at (-1.55,-2.95) {$\times$};
\foreach \j in {0,1} {\fill[corange] (-0.75,-2.8-0.3*\j) circle (1.6pt);}
\foreach \i in {0,...,2} {\foreach \j in {0,1} {\fill[corange] (0.2+0.24*\i,-2.8-0.3*\j) circle (1.6pt);}}
\foreach \i in {0,...,3} {\foreach \j in {0,...,2} {\fill[corange] (1.3+0.22*\i,-2.65-0.3*\j) circle (1.6pt);}}
\node at (-0.75,-3.7) {\small $f=1$};
\node at (0.44,-3.7) {\small $f=2$};
\node at (1.63,-3.7) {\small $f=3$};
\node at (2.75,-2.95) {$\cdots$};
\node at (0,-4.5) {$Z(x)=\displaystyle\sum_{\omega}\int d\tau\,\prod\Gp(\cdots)\,\omega^{-1}(u)\,|x|_p^{-z}$};
\draw[->] (gamma) -- (CB.north);
\draw[->] (LG) |- node[pos=0.3,right,align=left]{\small Mellin\\ \small inversion} ([yshift=-4mm]CB.north east);
\node[rel] (local) at (-5.75,-3.4) {$F=\mathbb{C}$:\\ $S^2$ partition\\ function};
\draw[dashed] (local.east) -- (CB.west);
\node[b] (H1) at (-5.3,-7.0) {$|x|_p<1$\\ Higgs vacua $Q_i$};
\node[b] (W) at (0,-7.0) {$|x|_p=1$\\ $\Omega^{\rm JK}$ $+$ flux sectors};
\node[b] (H2) at (5.3,-7.0) {$|x|_p>1$\\ Higgs vacua $\tilde Q_j$};
\draw[->] ([xshift=-10mm]CB.south) -- (H1.north);
\draw[->] (CB.south) -- (W.north);
\draw[->] ([xshift=10mm]CB.south) -- (H2.north);
\node[b] (WZ) at (0,-9.1) {$Z(1)=Z_{\rm WZ}$, \ $W=X\det M$};
\draw[->] (W) -- node[right]{\small $x\to1$} (WZ);
\node[rel] (cg) at (5.75,-3.4) {Coulomb gas\\ on the\\ Bruhat-Tits tree};
\draw[dashed] (cg.west) -- (CB.east|-cg.west);
\node[rel] (gap) at (-5.3,-9.1) {one-dimensional\\ index};
\draw[dashed] (W.south west) -- (gap.north east);
\node[rel] (U2) at (5.3,-9.1) {$U(2)$: truncated\\ vortices};
\draw[dashed] (H2.south) -- (U2.north);
\end{tikzpicture}
\caption{Overview of the construction and of the main results. The one-loop factors of the chiral multiplets (Section~\ref{sec:chiral}) and the Landau-Ginzburg kernel (Section~\ref{sec:gauge}) determine the Coulomb branch integral (Section~\ref{sec:gauge}) over the circle of holonomies and the flux sectors, i.e.\ the ramified characters of conductor $p^f$. Evaluating this integral for all values of the Fayet-Iliopoulos parameter $x\in\Qp^\times$ gives the two Higgs phases and the wall between them (Section~\ref{sec:genN}), and at $x=1$ one obtains the Wess-Zumino partition function (Section~\ref{sec:duality}). The dashed lines indicate the relations to the $S^2$ partition function, to the Coulomb gas on the Bruhat-Tits tree, to the one-dimensional index and to the nonabelian theories (Sections~\ref{sec:gauge}, \ref{sec:duality}, \ref{sec:coulombgas} and \ref{sec:nonabelian}).}
\label{fig:overview}
\end{figure*}

The logical structure of the paper is summarized in Figure~\ref{fig:overview}. The upper row shows the two ingredients of the construction. The localization computation on the circle gives the Tate gamma function as the one-loop factor of a chiral multiplet, and the Landau-Ginzburg integral over $\Qp$-valued fields defines the partition function. Mellin inversion of this integral leads to the Coulomb branch integral in the middle of the figure. Its integration domain is the space of characters of $\Qp^\times$, i.e.\ a circle of holonomies times a discrete set of flux sectors labeled by the conductor $p^f$. The lower part of the figure shows the result of the evaluation of this integral. For $|x|_p\neq1$ one finds two Higgs phases, on the unit sphere $|x|_p=1$ the flux sectors are switched on according to the depth of $x$ near $1$, and at $x=1$ one obtains the partition function of a Wess-Zumino model. The dashed lines indicate the complex counterpart of the construction, the Coulomb gas realization on the Bruhat-Tits tree, the comparison with the one-dimensional index and the nonabelian generalization.

Let us also comment on the status of these results. The localization computation on the circle gives the unramified one-loop factors at a fixed value of the Coulomb branch scalar, and the Mellin inversion of the proposed Landau-Ginzburg kernel fixes their extension to the ramified sectors. The Coulomb gas realization of Section~\ref{sec:coulombgas} provides a physical system producing these partition functions, although without manifest supersymmetry, while a gauge theory path integral producing the kernel remains an open problem. The equality for two flavors at $x=1$ is an equality of partition functions, and the classical singlet branch of the Wess-Zumino model is discussed in Section~\ref{sec:duality}. Note also that for $|x|_p\neq1$ our results reduce to identities of the one-dimensional theory for an arbitrary fugacity, while the dependence on the unit part of $x$ cannot be seen in one dimension.

\subsection{Connections to the literature}

Integrals of additive and multiplicative characters over a field were studied as hypergeometric functions over an arbitrary locally compact or finite field in \cite{Gelfand:2004hyper}. There the gamma function of every multiplicative character is defined as the Mellin transform of the additive character, and the generalized hypergeometric functions as the Mellin transforms of the additive characters of sums of monomials. Our mirror representation of Section~\ref{sec:gauge} is a special case of the latter. In particular, the hypergeometric function of Gaussian type
\begin{equation}
G(\pi,z)=\int\pi_2(t)\,\pi_3(1-t)\,\pi_4(1-zt)\,d^\times t
\end{equation}
was studied there, and its Mellin-Barnes representation was obtained as an integral over all unitary characters, including the ramified ones. Over $\Qp$ this function is, up to elementary factors, the two-flavor partition function of Section~\ref{sec:duality}, and its Mellin-Barnes representation is our Coulomb branch integral. In the non-Archimedean case, this function was represented in \cite{Gelfand:2004hyper} as a regularized Laurent series. Here we evaluate the character sum separately in the two Higgs regions and on each stratum of the unit sphere. At $x=1$ this gives the Barnes identity of Section~\ref{sec:duality}. Barnes identities for representations of $GL_2$ over non-Archimedean local fields were studied in \cite{Li:1983Barnes}, and a new proof for principal series representations, based on an addition formula for local gamma factors, was given in \cite{Zhu:2019local}. Our interest in the Barnes evaluation is its interpretation as an equality of partition functions at a distinguished value of the Fayet-Iliopoulos parameter. Other $p$-adic analogues of the Barnes lemmas in terms of local zeta functions were obtained in \cite{Jepsen:2018dqp}. Our identities are written in terms of $\Gp$ and include the ramified characters, which is what is needed for the gauge theory interpretation.

A related example from conformal field theory is the triple integral arising in the Liouville model. Its $p$-adic analogue was evaluated in closed form as a ratio of local gamma functions in \cite{Bui:2012Triple}, by reducing it to a double integral with the help of the $SL_2(\Zp)$ symmetry, and the real and $q$-deformed versions were related there to constant term identities of Dyson and Macdonald type.\footnote{I.G. thanks Vadim Schechtman for correspondence by email concerning $p$-adic integrals.}

Over finite fields, hypergeometric functions are defined as twisted exponential sums \cite{Gelfand:2004hyper}. These sums are arithmetic analogues of the integral representation of GKZ hypergeometric functions, and their $p$-adic cohomological counterpart was constructed in \cite{Fu:2018gkz}, see also \cite{Greene:1987finite,Katz:1990exp,Beukers:2015finite}. Finite field hypergeometric sums, in which Gauss sums play the role of gamma functions, appear in the arithmetic of mirror symmetry \cite{Candelas:2000fq,Candelas:2004sk,Whitcher:2020sgc}. In particular, the numbers of points of mirror Calabi-Yau varieties over finite fields turn out to be related to each other. Note also that Mellin-Barnes integrals over the unitary dual $\mathbb{Z}\times\mathbb{R}$ of $\mathbb{C}^\times$, the complex analogue of our Coulomb branch, appear in the theory of hypergeometric functions of the complex field \cite{Neretin:2019xze}, and complex hypergeometric integrals were obtained from superconformal indices of four-dimensional gauge theories \cite{Sarkissian:2023rwb}. In a different direction, $p$-adic properties of vertex functions of three-dimensional $\mathcal{N}=4$ theories were studied by means of three-dimensional mirror symmetry \cite{Smirnov:2023wbe}, and truncated $p$-adic series were used for the computation of zeta functions of Calabi-Yau varieties \cite{Kuusela:2026pks}. In these works the $p$-adic numbers enter through the arithmetic of the coefficients, while in our construction they enter through the Coulomb branch.

Free field theories over local fields whose kinetic terms are given by the Vladimirov derivatives attached to the local components of a Hecke character were studied in \cite{Huang:2020aao}. Their Green's functions are given by Tate's thesis, the local $L$-factors appear in their normalizations, and they satisfy an adelic product formula. A family of such adelic conformal field theories leads to a physical interpretation of quadratic reciprocity \cite{Huang:2022pjb}. These works are close in spirit to the local field picture and to the adelic product discussed in Section~\ref{sec:gauge}, although they do not involve supersymmetry, a gauge sector or flux sectors. Adelic products of $p$-adic amplitudes and their subtleties were revisited in \cite{Jepsen:2022pkn}, and $p$-adic AdS/CFT on the Tate curve, i.e.\ on the quotient of the Bruhat-Tits tree by a discrete dilatation, was proposed as a model of finite temperature in \cite{Huang:2024ilq}. Recently, adelic sigma models were introduced in \cite{Hartnoll:2026adelic}. In these models a particle moves on an adelic homogeneous space, such as the forest of all Bruhat-Tits trees, the diagonal rational symmetry is gauged, and the partition functions are given in terms of $L$-functions. Note that our circle of length $\ln p$ and the discrete radial direction $p^{\mathbb{Z}}$ of the Coulomb branch involve the same kind of quotient.

Our approach is also close in spirit to recent works relating $L$-functions to supersymmetric gauge theories in the context of the Langlands program \cite{Ben-Zvi:2024agc,Hilburn:2021akd,Huang:2009ee}.\footnote{In the relative Langlands duality \cite{Ben-Zvi:2024agc}, periods and $L$-functions are attached to Hamiltonian spaces of dual groups. This duality can be regarded as an arithmetic analogue of the electric-magnetic duality of boundary conditions in four-dimensional $\mathcal{N}=4$ super Yang-Mills theory. The simplest example is Tate's thesis, where the functional equation of abelian $L$-functions follows from the Fourier transform, i.e.\ from a symmetry of the Hamiltonian $\mathbb{G}_m$-space $T^*\mathbb{A}^1$. A geometric version of Tate's thesis was proved in \cite{Hilburn:2021akd} and interpreted as an instance of three-dimensional mirror symmetry between a pure hypermultiplet and a $U(1)$-gauged hypermultiplet. Earlier, the global zeta integral of Tate's thesis was interpreted in \cite{Huang:2009ee} as a path integral of a ``$GL(1)$ current group'' on a number field, where it was proposed that insertions of 't~Hooft operators in a hypothetical three-dimensional theory induce Hecke character insertions. In a few words, our construction can be regarded as a physical counterpart of the arithmetic side of these constructions at the level of explicit partition functions. The chiral multiplet is computed by Tate's local zeta integral, and the gauge integral runs over the characters of $\Qp^\times$. In our local construction, the ramified characters label flux sectors.} Our contribution is to identify the conductor sectors with gauge theory fluxes and to compute their effect on the phase structure for an arbitrary number of flavors. The valuation of $x$ selects the Higgs expansions, while on the wall the depth $v_p(1-x)$ determines which conductor levels contribute. In this way we resolve the dependence on the arithmetic theta angle, which is lost upon averaging over the units.

\section{Supersymmetry over \texorpdfstring{$p$}{p}-adic numbers: three frameworks}\label{sec:susyQp}

Before turning to gauge theories, let us discuss what one may mean by supersymmetry over the $p$-adic numbers. In the usual setting, fields are maps from spacetime to a target space, and supersymmetry relates bosonic and fermionic fields. Over $\Qp$ one has to decide where the $p$-adic numbers enter. There are three natural possibilities, which are summarized in Table~\ref{tab:frameworks}.
\begin{itemize}
\item \textbf{Framework A}: the fields take values in $\Qp$.
\item \textbf{Framework B}: spacetime is $p$-adic, while the fields take values in $\mathbb{R}$ or $\mathbb{C}$.
\item \textbf{Framework C}: spacetime and fields are Archimedean, while the $p$-adic numbers enter through the gauge group, i.e.\ through the Coulomb branch, and through the parameters of the theory.
\end{itemize}
In this paper we will use framework C. Let us briefly explain why.

\begin{table*}[t]
\centering
\small
\begin{tabular}{@{}p{0.14\textwidth}p{0.26\textwidth}p{0.26\textwidth}p{0.26\textwidth}@{}}
\hline\hline
 & Framework A & Framework B & Framework C \\
\hline
spacetime & a point or $\Qp^n$ & $\Qp^n$ or $\Zp$ & circle of length $\ln p$ \\
fields & $\Qp$, Grassmann algebra over $\Qp$ & $\mathbb{R}$, $\mathbb{C}$, Grassmann algebra over $\mathbb{C}$ & $\mathbb{C}$, Grassmann algebra over $\mathbb{C}$ \\
$p$-adic input & target space & spacetime & Coulomb branch and parameters \\
localization & no positivity, fermions decouple & works as over $\mathbb{R}$ & works as over $\mathbb{R}$ \\
one-loop factors & none & products over the Vladimirov spectrum & Tate gamma function $\Gp$ \\
\hline\hline
\end{tabular}
\caption{Three meanings of ``supersymmetry over $\Qp$''.}
\label{tab:frameworks}
\end{table*}

\paragraph*{Framework A: $p$-adic fields.} In this framework one uses the superanalysis over $\Qp$, introduced by Vladimirov and Volovich \cite{Vladimirov:1984osz,Vladimirov:1984superanalysis2} and developed further in \cite{Khrennikov:1997super,Dragovich:2005we}, see also \cite{Schwarz:2008zzb}. Historically, this framework was the basis of $p$-adic superstrings \cite{Arefeva:1988qi}. Grassmann variables are defined algebraically, and the Berezin integral makes sense over any field. However, there are three obstructions to a supersymmetric path integral. First, the Haar integral of a complex-valued function is a complex number, while the Berezin integral of $\Qp$-valued functions is a $p$-adic number, so that the bosonic and fermionic determinants live in different fields and cannot cancel. Second, the natural integrands, such as additive characters of the action, are locally constant and have no fermionic terms in their Grassmann expansion. Third, $\Qp$ is not ordered, and there is no positivity argument for $Q$-exact deformations. One may replace the fermions by the absolute value of the Jacobian of the Nicolai map. The resulting integral localizes onto the $\Qp$-rational vacua, but it counts them without signs and does not give an analogue of the Witten index.

\paragraph*{Framework B: $p$-adic spacetime.} In this framework spacetime is $p$-adic, while the fields take real or complex values. This is the setting of $p$-adic quantum mechanics with complex wave functions \cite{Vladimirov:1988bd,Vladimirov:1994wi}, of scalar $p$-adic field theories \cite{Lerner:1989scalar} and of fermionic models \cite{Lerner:2000rw,Gubser:2017qed}. Supersymmetric sigma models on $p$-adic fields were considered already in \cite{Gracey:1990ir}, and a supersymmetric worldsheet action over $\Qp$ was proposed in \cite{Garcia-Compean:2022pjw}. Since the fields are complex, localization works as in the Archimedean case, and the only new ingredient is the kinetic term, which is given by the Vladimirov operator \cite{Vladimirov:1994wi}. For instance, supersymmetric quantum mechanics with Euclidean time $t\in\Zp$ can be solved exactly. However, its one-loop determinants are products over the spectrum of the Vladimirov operator, which are not related to the integral identities of supersymmetric dualities.

\paragraph*{Framework C: $p$-adic gauge sector.} As we will see, the Tate gamma function is the one-loop determinant of an ordinary $\mathcal{N}=4$ chiral multiplet on a circle of length $\ln p$, while the $p$-adic structure enters through the gauge sector. The Coulomb branch of a $U(1)$ gauge theory becomes the unitary dual of $\Qp^\times$, and the theory depends on a parameter $x\in\Qp^\times$. Localization works as over $\mathbb{R}$, and the partition functions are precisely the integrals which appear in $p$-adic analogues of hypergeometric identities. Moreover, as we will see in Section~\ref{sec:gauge}, the absolute value of $x$ plays the role of the Fayet-Iliopoulos parameter and its unit part plays the role of the theta angle, while the mirror description of the theory is a Landau-Ginzburg model of framework A.

\section{The Tate gamma function from localization}\label{sec:chiral}

Let us consider Euclidean time on a circle of circumference $\beta=\ln p$, expand the fields in the modes $e^{i\omega_kt}$, $\omega_k=2\pi k/\beta$, and keep the modes with $|k|\le K$. For each mode we take a chiral multiplet $(\phi_k,\psi_k)$ and a Fermi multiplet $(\chi_k,G_k)$ with
\begin{equation}
\begin{aligned}
&Q\phi_k=\psi_k,\quad Q\psi_k=\lambda_k\phi_k,\qquad \lambda_k=s+i\omega_k,\\
&Q\chi_k=G_k,\quad QG_k=\mu_k\chi_k,\qquad \mu_k=\tilde s+i\omega_k.
\end{aligned}
\end{equation}
We complexify the fields and take the barred modes in the dual representation. Suppressing $k$, we set
\[
\begin{aligned}
Q\bar\phi&=\bar\psi,& Q\bar\psi&=-\lambda\bar\phi,\\
Q\bar\chi&=\bar G,& Q\bar G&=-\mu\bar\chi .
\end{aligned}
\]
Thus $Q^2$ acts with opposite weights on each pair of dual modes. In particular, for $V_k=\bar\phi_k\psi_k+\bar\chi_kG_k$ we have $Q^2V_k=0$ off shell and
\[
QV_k=\lambda_k\bar\phi_k\phi_k+\bar\psi_k\psi_k
+\bar G_kG_k-\mu_k\bar\chi_k\chi_k .
\]
For $g>0$ we integrate $e^{-g\sum_k QV_k}$ on the bosonic cycle $\bar\phi=\phi^*$, $\bar G=G^*$. For $\operatorname{Re}s>0$ the Gaussian decay permits integration by parts in the $Q$ Ward identity. With the measure $d^2\phi\,d^2G/\pi^2$ and the Berezin orientation fixed by $Z_K(s,s)=1$, the bosons give $1/(g^2\lambda_k)$ and the fermions give $g^2\mu_k$. Hence
\begin{equation}
Z_K(s,\tilde s)=\prod_{|k|\le K}\frac{\tilde s+i\omega_k}{s+i\omega_k},\qquad \operatorname{Re}s>0 .
\end{equation}
We will need the Tate gamma function \cite{Tate:1950thesis}
\begin{equation}\label{eq:Gpmain}
\Gp(s)=\frac{1-p^{s-1}}{1-p^{-s}},
\end{equation}
see Appendix~\ref{sec:analysis} for its basic properties. Combining the modes $k$ and $-k$ and using $\sinh\xi=\xi\prod_{k\ge1}(1+\xi^2/\pi^2k^2)$, one finds without any zeta regularization
\begin{equation}\label{eq:pair}
\lim_{K\to\infty}Z_K(s,1-s)=\frac{\sinh\frac{\beta(1-s)}{2}}{\sinh\frac{\beta s}{2}}=p^{\frac12-s}\,\Gp(s).
\end{equation}
The factor $p^{1/2-s}$ is the analogue of the Casimir energy factor. In the conventions of Hori, Kim and Yi \cite{Hori:2014tda}, written in hyperbolic variables, a chiral multiplet contributes
\begin{equation}
-\frac{\sinh\big[\big(q(u)+(\frac R2-1)\zeta+f\cdot a\big)/2\big]}{\sinh\big[\big(q(u)+\frac R2\zeta+f\cdot a\big)/2\big]},
\end{equation}
where $q(u)$ is the gauge charge times the Coulomb branch variable, $R$ is the $R$-charge, $f\cdot a$ stands for the flavor chemical potentials and $\mathfrak y=e^{\zeta/2}$ is the refinement fugacity. Setting $\zeta=\beta=\ln p$ and $\beta s=q(u)+R\zeta/2+f\cdot a$ reproduces \eqref{eq:pair}. This identifies the determinant of our $Q$-complex with that of an $\mathcal N=4$ chiral multiplet at $\mathfrak y=\sqrt p$. The computation determines the unramified factor at a fixed background holonomy. For a gauge- and flavor-neutral superpotential monomial of $R$-charge two the parameters sum to one. In particular, a pair with opposite charges and parameters $s$ and $1-s$ admits a mass term, in agreement with $\Gp(s)\Gp(1-s)=1$.

\section{Coulomb branch, flux sectors and theta angle}\label{sec:gauge}

\begin{figure}[t]
\centering
\begin{tikzpicture}[>=latex,font=\footnotesize]
\fill[cblue!10] (0,0) circle (0.95);
\draw[very thick,cblue] (0,0) circle (0.95);
\draw[->,thick,cblue] (0.95,0) arc (0:55:0.95);
\node[align=center] at (0,0) {unramified\\[1pt] $|\cdot|_p^{z}$};
\node[cblue] at (0,1.3) {holonomy $\tau$};
\node[cblue] at (0,-1.3) {$f=0$};
\draw[cgray,dashed] (1.4,-1.5) -- (1.4,1.55);
\foreach \j in {0,1,2} { \fill[corange] (1.95,0.4-\j*0.4) circle (2.2pt); }
\foreach \i in {0,1,2} { \foreach \j in {0,...,3} { \fill[corange] (2.7+\i*0.28,0.6-\j*0.4) circle (2.2pt); } }
\foreach \i in {0,...,5} { \foreach \j in {0,...,4} { \fill[corange] (3.95+\i*0.24,0.8-\j*0.4) circle (1.8pt); } }
\node at (5.85,0) {\large $\cdots$};
\node at (1.95,-1.3) {$f=1$};
\node at (2.98,-1.3) {$f=2$};
\node at (4.55,-1.3) {$f=3$};
\draw[decorate,decoration={brace,amplitude=5pt},thick,corange!80!black] (1.75,1.15) -- (6.2,1.15) node[midway,above=6pt,text=black] {flux sectors (ramified characters)};
\end{tikzpicture}
\caption{The Coulomb branch of a $p$-adic $U(1)$ gauge theory, i.e.\ the unitary dual of $\Qp^\times=p^{\mathbb{Z}}\times\Zp^\times$. The circle of unramified characters is computed by localization, and the ramified characters, grouped by the conductor $p^f$, play the role of the flux sectors.}
\label{fig:coulomb}
\end{figure}
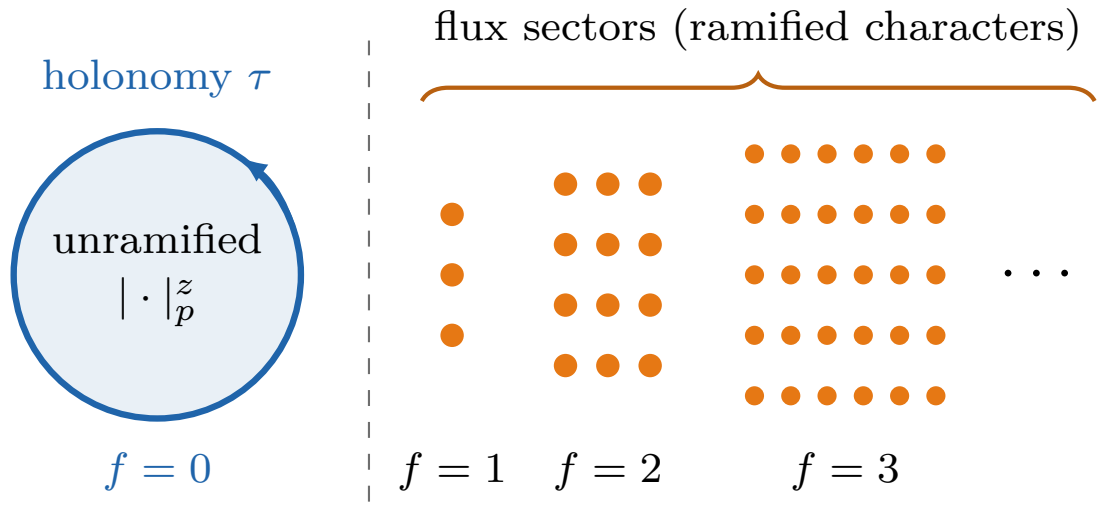

In this section, we couple the chiral multiplets of Section~\ref{sec:chiral} to a $U(1)$ gauge field. Over $\Qp$ the Coulomb branch of such a theory is the unitary dual of the multiplicative group $\Qp^\times$, so let us first recall the structure of its characters. Every quasi-character of $\Qp^\times\simeq p^{\mathbb{Z}}\times\Zp^\times$ has the form
\begin{equation}\label{eq:qchar}
\chi(x)=\omega(u)\,|x|_p^{z},\qquad x=p^vu,\quad u\in\Zp^\times,\quad z=\sigma+i\tau,
\end{equation}
where $\omega$ is a character of $\Zp^\times$ of conductor $p^f$ and $\tau\in\mathbb{R}/\frac{2\pi}{\ln p}\mathbb{Z}$. These characters label the points of the Coulomb branch, see Figure~\ref{fig:coulomb}. Namely, $\sigma$ is the real scalar of the vector multiplet, $\tau$ is the holonomy around the circle, and $\omega$ labels a discrete flux sector. We denote by $n_f$ the number of characters of conductor exactly $p^f$. One has $n_0=1$, $n_1=p-2$ and $n_f=(p-1)^2p^{f-2}$ for $f\ge2$, see Appendix~\ref{sec:characters}.

Let us couple $N$ chiral multiplets of charge $+1$ and parameters $a_i$, and $N$ of charge $-1$ and parameters $b_j$, to a $U(1)$ gauge field, and put $\Sigma=\sum_i(a_i+b_i)$. In one dimension the gauge field enters through $s\to s\pm z$, and the positivity of the bosonic integrals fixes the contour, $-\operatorname{Re}a_i<\sigma<\operatorname{Re}b_j$. By \eqref{eq:pair} the integral over the holonomy gives
\begin{equation}\label{eq:gauged}
p^{N-\Sigma}\int d\nu(\tau)\prod_{i=1}^{N}\Gp(a_i+z)\,\Gp(b_i-z),
\end{equation}
where $d\nu$ is the normalized measure on the circle. Write $M(w)$ for the product of gamma factors in \eqref{eq:gauged}, with $w=p^{-z}$, and put $r=p^{\Sigma-N}$. Then $M(0)=M(\infty)=r$. We use the reduced Jeffrey-Kirwan residue $\Omega^{\rm JK}$, defined as the sum of the finite nonzero residues of $M(w)\,dw/w$ inside the contour. The pole at the origin gives
\[
\int d\nu\,M(w)=\Omega^{\rm JK}+r .
\]
Thus \eqref{eq:gauged}, which includes the matter vacuum energy, equals $r^{-1}\Omega^{\rm JK}+1$. We strip off this common matter prefactor in the local-field partition function below and restore the one-dimensional normalization in Section~\ref{sec:duality}.

Let us now turn on a parameter $x\in\Qp^\times$, which plays the role of the complexified Fayet-Iliopoulos parameter and couples through $\chi^{-1}(x)$. We define the partition function as
\begin{multline}\label{eq:Zx}
Z(x)=\sum_{\omega}\int d\nu(\tau)\,\prod_{i}\Gamma_p\big(\omega\,|\cdot|_p^{a_i+z}\big)\\
\times\prod_j\Gamma_p\big(\omega^{-1}|\cdot|_p^{b_j-z}\big)\;\omega^{-1}(u)\,|x|_p^{-z},
\end{multline}
where $u$ is the unit part of $x=p^vu$ and $\Gamma_p(\chi)$ is the Tate gamma factor of the quasi-character $\chi$ \cite{Tate:1950thesis}. For $\chi=|\cdot|_p^{s}$ it reduces to \eqref{eq:Gpmain}, and it is defined with respect to the additive character $\psi_p$ for the charge $+1$ fields and $\bar\psi_p$ for the charge $-1$ fields. For a ramified character of conductor $p^f$ one has
\begin{equation}\label{eq:rootnumber}
\Gamma_p\big(\omega|\cdot|_p^{e}\big)=\epsilon_\omega\,p^{f(e-1/2)},\qquad |\epsilon_\omega|=1 .
\end{equation}
The root numbers cancel between the two charges, and the integrand of every ramified sector equals $r^f$. Thus the ramified sectors contribute only for $|x|_p=1$, and the average of $Z$ over the unit part of $x$ projects onto the unramified sector computed by localization.

The meaning of the flux sectors becomes clear from the mirror description. The Tate gamma factor is the Mellin transform of the additive character \cite{Gelfand:1969rep},
\begin{equation}\label{eq:tateint}
\int_{\Qp^\times}\psi_p(y)\,|y|_p^{e}\,\chi(y)\,d^\times y=\Big(1-\frac1p\Big)^{-1}\Gamma_p\big(\chi|\cdot|_p^{e}\big),
\end{equation}
which is the $p$-adic counterpart of $\Gamma(s)=\int_0^\infty e^{-y}y^{s-1}dy$. Fourier analysis on $\Qp^\times$ then gives
\begin{multline}\label{eq:mirror}
Z(x)=\Big(1-\frac1p\Big)^{2N}\int\prod_{i}\psi_p(y_i)\,|y_i|_p^{a_i}\,d^\times y_i\\
\times\prod_{j}\psi_p(-\tilde y_j)\,|\tilde y_j|_p^{b_j}\,d^\times\tilde y_j\;\delta^\times\Big(\frac{\prod_iy_i}{\prod_j\tilde y_j},x\Big),
\end{multline}
where $\delta^\times$ is the delta function with respect to the multiplicative measure $d^\times y$. This is the $p$-adic analogue of the Landau-Ginzburg mirror of a gauged linear sigma model \cite{Hori:2000kt}. The variables $y_i,\tilde y_j$ play the role of $e^{-Y}$, the additive character replaces $e^{-W}$, and $x$ is the analogue of $e^{-t}=e^{-\xi+i\theta}$. Therefore $|x|_p$ plays the role of the Fayet-Iliopoulos parameter, while the unit part $u$ of $x$ is the $p$-adic theta angle. The ramified characters are Fourier dual to $u$, in the same way as the fluxes on $S^2$ are Fourier dual to $\theta$. If one takes \eqref{eq:mirror} as the definition of the theory, the flux sectors and their weights are derived rather than imposed.

The definition \eqref{eq:Zx} makes sense for every local field $F$, with the gamma factors $\Gamma_F$ and the unitary dual of $F^\times$. For $F=\mathbb{C}$ the gamma function of Gelfand, Graev and Retakh \cite{Gelfand:2004hyper} is
\begin{equation}
\Gamma_{\mathbb{C}}(\lambda,\mu)=i^{\lambda-\mu}\,\frac{\Gamma(\lambda)}{\Gamma(1-\mu)},\qquad \lambda=s-\frac m2,\quad \mu=s+\frac m2 .
\end{equation}
Up to the phase, this is the one-loop determinant $\Gamma(s-\frac m2)/\Gamma(1-s-\frac m2)$ of a chiral multiplet on $S^2$ in the flux sector $m$ \cite{Benini:2012ui,Doroud:2012xw}, and $\chi^{-1}(x)=e^{-im\theta}|x|_{\mathbb{C}}^{-s}$ reproduces the Fayet-Iliopoulos and theta terms. Thus $Z_{\mathbb{C}}$ is the $S^2$ partition function, and \eqref{eq:mirror} becomes the statement of Gomis and Lee \cite{Gomis:2012wy}. The $p$-adic theory is therefore neither one-dimensional nor two-dimensional. It is the $\Qp$-version of the $S^2$ partition function, in which the radial part of $F^\times$ is discrete and its dual, the Coulomb branch, becomes a circle. The dictionary between the two cases is collected in Table~\ref{tab:fields}.\footnote{For the remaining Archimedean case $F=\mathbb{R}$ the unitary dual is $\mathbb{Z}_2\times\mathbb{R}$, and the gamma factors are $\Gamma(\frac s2)/\Gamma(\frac{1-s}{2})$ and $\Gamma(\frac{s+1}{2})/\Gamma(\frac{2-s}{2})$ for the trivial and the sign character. Two holonomy sectors, gamma functions with halved arguments and a theta angle taking the values $0$ and $\pi$ are precisely the features of the partition functions on $\mathbb{RP}^2$ \cite{Kim:2013ola}.}

\begin{table}[t]
\centering
\footnotesize
\setlength{\tabcolsep}{5pt}
\renewcommand{\arraystretch}{1.25}
\begin{tabular}{@{}l@{\hspace{8pt}}l@{\hspace{12pt}}l@{}}
\hline\hline
 & $F=\mathbb{C}$ & $F=\Qp$ \\
\hline
$F^\times$ & $U(1)\times\mathbb{R}_{>0}$ & $\Zp^\times\times p^{\mathbb{Z}}$ \\
unitary dual & $\mathbb{Z}\times\mathbb{R}$ & $\widehat{\Zp^\times}\times S^1$ \\
flux sectors & $m\in\mathbb{Z}$ & ramified characters \\
Coulomb branch & $\sigma\in\mathbb{R}$ & $\tau\in\mathbb{R}/\frac{2\pi}{\ln p}\mathbb{Z}$ \\
theta angle & $\theta\in U(1)$ & $u\in\Zp^\times$ \\
gamma factor & $\frac{\Gamma(s-m/2)}{\Gamma(1-s-m/2)}$ & $\frac{1-p^{s-1}}{1-p^{-s}}$ \\
partition function & $S^2$ & this work \\
\hline\hline
\end{tabular}
\caption{The partition function \eqref{eq:Zx} for $F=\mathbb{C}$ and $F=\Qp$.}
\label{tab:fields}
\end{table}

The local field picture also clarifies the role of the adelic product. For unramified characters the gamma factors are $\Gamma_v(s)=L_v(s)/L_v(1-s)$ at every place $v$, with $L_{\mathbb{R}}(s)=\pi^{-s/2}\Gamma(\frac s2)$. Since the completed zeta function $\xi(s)=L_{\mathbb{R}}(s)\prod_pL_p(s)$ satisfies $\xi(s)=\xi(1-s)$, one finds formally
\begin{equation}\label{eq:adelic}
\Gamma_{\mathbb{R}}(s)\prod_p\Gp(s)=\frac{\xi(s)}{\xi(1-s)}=1,
\end{equation}
where the quotient is understood by meromorphic continuation. For ramified characters the same statement follows from the product formula for the local $\varepsilon$-factors \cite{Tate:1950thesis}. This is the mechanism behind the adelic formula of Freund and Witten for the Veneziano amplitude \cite{Freund:1987ck}, and it suggests that the adelic product of the local partition functions is a natural object to study.

\section{Phases and the singular point}\label{sec:genN}

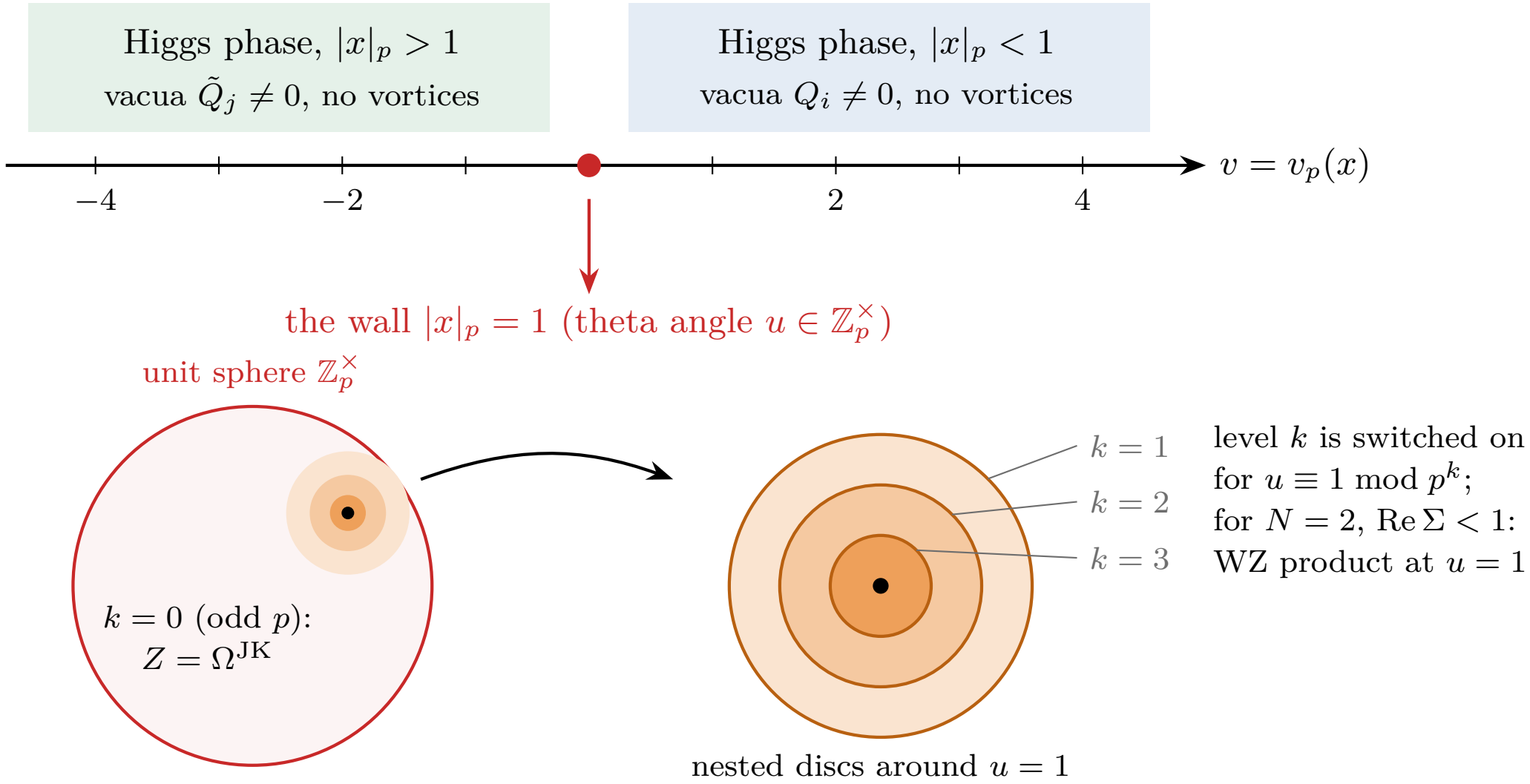
\begin{figure*}[t]
\centering
\begin{tikzpicture}[scale=1.0,>=Stealth]
\fill[cgreen!12] (-5.0,0.3) rectangle (-0.35,1.45);
\fill[cblue!12] (0.35,0.3) rectangle (5.0,1.45);
\node at (-2.65,1.08) {\small Higgs phase, $|x|_p>1$};
\node at (-2.65,0.62) {\footnotesize vacua $\tilde Q_j\neq0$, no vortices};
\node at (2.65,1.08) {\small Higgs phase, $|x|_p<1$};
\node at (2.65,0.62) {\footnotesize vacua $Q_i\neq0$, no vortices};
\draw[thick,->] (-5.2,0) -- (5.5,0) node[right] {\small $v=v_p(x)$};
\foreach \v in {-4,...,4} { \draw (\v*1.1,0.08) -- (\v*1.1,-0.08); }
\foreach \v in {-4,-2,2,4} { \node[below] at (\v*1.1,-0.1) {\footnotesize $\v$}; }
\fill[cred] (0,0) circle (3pt);
\draw[->,cred,thick] (0,-0.3) -- (0,-1.15);
\node[cred] at (0,-1.4) {\small the wall $|x|_p=1$ (theta angle $u\in\Zp^\times$)};
\begin{scope}[shift={(0,-3.75)}]
\fill[cred!5] (-3.0,0) circle (1.6);
\draw[thick,cred] (-3.0,0) circle (1.6);
\node[cred] at (-3.0,1.9) {\footnotesize unit sphere $\Zp^\times$};
\node[align=center] at (-3.4,-0.45) {\footnotesize $k=0$ (odd $p$):\\ \footnotesize $Z=\Omega^{\rm JK}$};
\fill[corange!20] (-2.15,0.65) circle (0.55);
\fill[corange!40] (-2.15,0.65) circle (0.34);
\fill[corange!70] (-2.15,0.65) circle (0.16);
\fill (-2.15,0.65) circle (1.6pt);
\draw[->,thick] (-1.5,0.95) to[out=20,in=160] (0.75,0.95);
\fill[corange!20] (2.6,0) circle (1.35);
\fill[corange!40] (2.6,0) circle (0.9);
\fill[corange!70] (2.6,0) circle (0.45);
\draw[thick,corange!80!black] (2.6,0) circle (1.35) (2.6,0) circle (0.9) (2.6,0) circle (0.45);
\fill (2.6,0) circle (2pt);
\node[below=1pt] at (2.6,-1.35) {\footnotesize nested discs around $u=1$};
\draw[cgray] (2.6+1.35*0.707,1.35*0.707) -- (4.35,1.25) node[right] {\footnotesize $k=1$};
\draw[cgray] (2.6+0.9*0.707,0.9*0.707) -- (4.35,0.75) node[right] {\footnotesize $k=2$};
\draw[cgray] (2.6+0.45*0.707,0.45*0.707) -- (4.35,0.25) node[right] {\footnotesize $k=3$};
\node[align=left,right] at (5.45,0.75) {\footnotesize level $k$ is switched on\\ \footnotesize for $u\equiv1\bmod p^k$;\\ \footnotesize for $N=2$, $\mathrm{Re}\,\Sigma<1$:\\ \footnotesize WZ product at $u=1$};
\end{scope}
\end{tikzpicture}
\caption{The structure of the partition function as a function of $x\in\Qp^\times$. For $|x|_p\neq1$ the partition function is a sum over Higgs vacua without vortex corrections. On the unit sphere it equals the reduced Jeffrey-Kirwan residue $\Omega^{\rm JK}$ at depth zero (odd $p$), while in the nested discs $x\equiv1\bmod p^k$ around $x=1$ the contributions of the flux sectors are switched on level by level, see \eqref{eq:wall}. For two flavors and $\operatorname{Re}\Sigma<1$, the value at $x=1$ is the Wess-Zumino partition function.}
\label{fig:phases}
\end{figure*}

For $\operatorname{Re}(a_i+b_j)>0$ and generic parameters the integral \eqref{eq:Zx} can be computed exactly. For $|x|_p<1$ the flux sectors drop out, and closing the contour on the poles of $\Gp(a_i+z)$ gives
\begin{equation}\label{eq:higgs}
Z(x)=\frac{p-1}{p}\sum_{i}|x|_p^{a_i}\prod_{j}\Gp(a_i+b_j)\!\prod_{k\neq i}\!\Gp(a_k-a_i),
\end{equation}
and for $|x|_p>1$ one obtains the same expression with $a_i\leftrightarrow b_j$ and $|x|_p^{a_i}\to|x|_p^{-b_j}$. On the unit sphere, let $k=v_p(1-x)$. The sum of $\omega^{-1}(x)$ over the characters of conductor $p^f$ equals $n_f$ for $f\le k$, $-\varphi(p^k)$ for $f=k+1$ and zero above, and one finds
\begin{equation}\label{eq:wall}
Z(x)=\Omega^{\rm JK}+(p-1)r(1-r)\sum_{j=0}^{k-1}(pr)^j .
\end{equation}
Here the character sum is ordered by increasing conductor. For $x\ne1$ on the wall it terminates after level $k+1$ by orthogonality. This structure, which is summarized in Figure~\ref{fig:phases}, has a simple interpretation.

\begin{itemize}
\item \emph{Higgs phases without vortices.} Each term of \eqref{eq:higgs} contains the classical factor $|x|_p^{a_i}$, the mesons $\Gp(a_i+b_j)$ and the remaining charged fields. This is the structure of Higgs branch localization on $S^2$, but the vortex corrections, which arise there from the towers of poles of the Euler gamma functions, are absent, since $\Gp$ has a single pole in each period.
\item \emph{The wall is a phase.} For odd $p$, on the depth-zero stratum $x\not\equiv1\bmod p$ the partition function equals the reduced residue $\Omega^{\rm JK}$. For $p=2$ this stratum is empty, since every unit lies in $1+2\mathbb Z_2$. As $x$ approaches $1$ $p$-adically, the flux sectors are switched on level by level.
\end{itemize}
The wall formula \eqref{eq:wall} admits a simple Hamiltonian interpretation. Let $\mathcal{H}_\infty$ be the space of locally constant functions on the unit sphere $\Zp^\times$, spanned by the characters $\omega$. We assign to $\omega$ the energy $\max(1,f_\omega)E_0$ in units of $1/\ln p$, where $E_0=N-\Sigma$ is the total vacuum energy of the chiral multiplets, and we let $u\in\Zp^\times$ act on $\omega$ by $\omega^{-1}(u)$. Then for $|x|_p=1$
\begin{equation}\label{eq:hilbinf}
\begin{aligned}
&Z(x)=\Omega^{\rm JK}+\Tr_{\mathcal{H}_\infty}x\,p^{-H},\\
&\Tr_{\mathcal{H}_\infty}u\,p^{-H}=\sum_\omega\omega^{-1}(u)\,r^{\max(1,f_\omega)} .
\end{aligned}
\end{equation}
The operator $u\,p^{-H}$ is trace class for $\operatorname{Re}\Sigma<N-1$ on the $L^2$ completion. Otherwise, for $u\ne1$, the trace denotes the conductor-ordered character sum, which terminates by orthogonality. In other words, the flux sectors behave as states on the $p$-adic sphere at infinity of the Coulomb branch, the conductor plays the role of the angular momentum, and the unit part of $x$ acts as a background holonomy. This discrete sum is reminiscent of the continuum contributions to twisted partition functions in noncompact quantum mechanics discussed by Lee and Yi \cite{Lee:2016dbm}.

We also introduce the constant
\begin{equation}\label{eq:AN}
\begin{aligned}
A_N&=\sum_\omega r^{\max(1,f_\omega)}=\frac{(p-1)\,r(1-r)}{1-pr}\\
&=-\Big(1-\frac1p\Big)\Gp(1+\Sigma-N),
\end{aligned}
\end{equation}
where the sum converges absolutely for $\operatorname{Re}\Sigma<N-1$ and runs over all characters of $\Zp^\times$, i.e.\ \eqref{eq:hilbinf} at $u=1$. Then the result \eqref{eq:wall} can be written in a closed form. For $pr\ne1$ and every unit $x\ne1$,
\begin{equation}\label{eq:singular}
Z(x)=Z(1)+\Big(1-\frac1p\Big)\,\Gp(1+\Sigma-N)\,|1-x|_p^{N-1-\Sigma},
\end{equation}
where $Z(1)=\Omega^{\rm JK}+A_N$ for $\operatorname{Re}\Sigma<N-1$ and denotes its meromorphic continuation elsewhere. At the balanced value $\Sigma=N-1$ one finds, with $v_p(1-x)=-\log_p|1-x|_p$,
\begin{equation}\label{eq:log}
Z(x)=\Omega^{\rm JK}+\Big(1-\frac1p\Big)^2\,v_p(1-x).
\end{equation}
Thus the expansion around the singular point contains exactly two terms. Since $\Zp^\times\setminus\{1\}$ is totally disconnected, there is no monodromy. Nevertheless, a logarithm appears at the pole of $\Gp(1+\Sigma-N)$, reminiscent of the logarithms of periods near a conifold point. While the Euler gamma function has poles at all non-positive integers, $\Gp$ has a single pole in each period, and over $\Qp$ the logarithm appears only at $\Sigma=N-1$ modulo $2\pi i/\ln p$. The exponent also has a simple meaning. As $x\to1$ a Coulomb vacuum escapes to infinity. Over $\mathbb{C}$ it runs off in the plane of $\sigma$ and $m$, where power counting gives the threshold $\operatorname{Re}\Sigma<N-1$. Over $\Qp$ it climbs the tower of flux sectors up to the level $v_p(1-x)+1$, and since $n_f\sim p^f$ grows as the area of a disc of radius $p^{f/2}$, one obtains the same threshold and the same exponent. Thus the conductor plays the role of $\sigma^2+m^2/4$.

\section{Barnes identity and the Wess-Zumino partition function}\label{sec:duality}

For two flavors at $x=1$ let us compare the following two theories.
\begin{itemize}
\item \textbf{Theory A}: the $U(1)$ gauge theory with two chiral multiplets of each charge and $W=0$.
\item \textbf{Theory B}: the Wess-Zumino model of the mesons $M_{ij}$ with parameters $a_i+b_j$ and a singlet $X$ with parameter $1-\Sigma$, with $W=X\det M$.
\end{itemize}
For $\operatorname{Re}(a_i+b_j)>0$ and $\operatorname{Re}\Sigma<1$ one finds
\begin{multline}\label{eq:barnes}
\int d\nu(\tau)\prod_{i=1}^{2}\Gp(a_i+z)\,\Gp(b_i-z)+\sum_{f\ge1}n_f\,p^{-f(2-\Sigma)}\\
=\Big(1-\frac1p\Big)\prod_{i,j=1}^{2}\Gp(a_i+b_j)\;\Gp(1-\Sigma).
\end{multline}
Equation~\eqref{eq:barnes} is the form of the local Barnes identity \cite{Li:1983Barnes,Zhu:2019local} relevant to our gauge theory.\footnote{To compare the kernels, take $F=\Qp$ in Theorem~5.1 of Zhu \cite{Zhu:2019local} and set $(c_1,c_2,d_1,d_2)= (|\cdot|_p^{-a_1},|\cdot|_p^{-b_1}, |\cdot|_p^{-b_2},|\cdot|_p^{-a_2})$. The reflection formula converts the reciprocal factors in Zhu's identity into the four matter factors. The signs from the two pairs cancel. The external characters are unramified, but the integration still runs over the full character group. Zhu's dual measure is $(1-p^{-1})^{-1}$ times ours, accounting for the prefactor on the right of \eqref{eq:barnes}. The substitution lies outside the initial domain of Zhu's Proposition~3.4, so the comparison requires meromorphic continuation with a pole-separating contour.} We give a direct derivation in the domain stated above to exhibit the flux contribution explicitly.

By the Gelfand-Graev beta integral \cite{Gelfand:1969rep}, the function $F_\lambda(x)=|1-x|_p^{-\lambda}$ has the Mellin transforms
\begin{equation}\label{eq:mellinF}
\begin{aligned}
M_{F_\lambda}\big(|\cdot|_p^{z}\big)&=\frac{\Gp(z)\,\Gp(\lambda-z)}{(1-\frac1p)\,\Gp(\lambda)},\\
M_{F_\lambda}\big(\omega|\cdot|_p^{z}\big)&=\frac{p^{-f(1-\lambda)}}{(1-\frac1p)\,\Gp(\lambda)},
\end{aligned}
\end{equation}
where $\omega$ has conductor $p^f$. The second expression is precisely the weight of a pair of chiral multiplets in the ramified sector. The Parseval identity \eqref{eq:parseval} applied to $F_\lambda F_\mu=F_{\lambda+\mu}$ gives \eqref{eq:barnes}. Note that the critical locus of Theory B has an additional branch of the free singlet $X$ at $M=0$, so that \eqref{eq:barnes} is an equality of partition functions rather than a full duality. The flux sectors are essential, since the unramified integral alone does not reproduce the right-hand side.

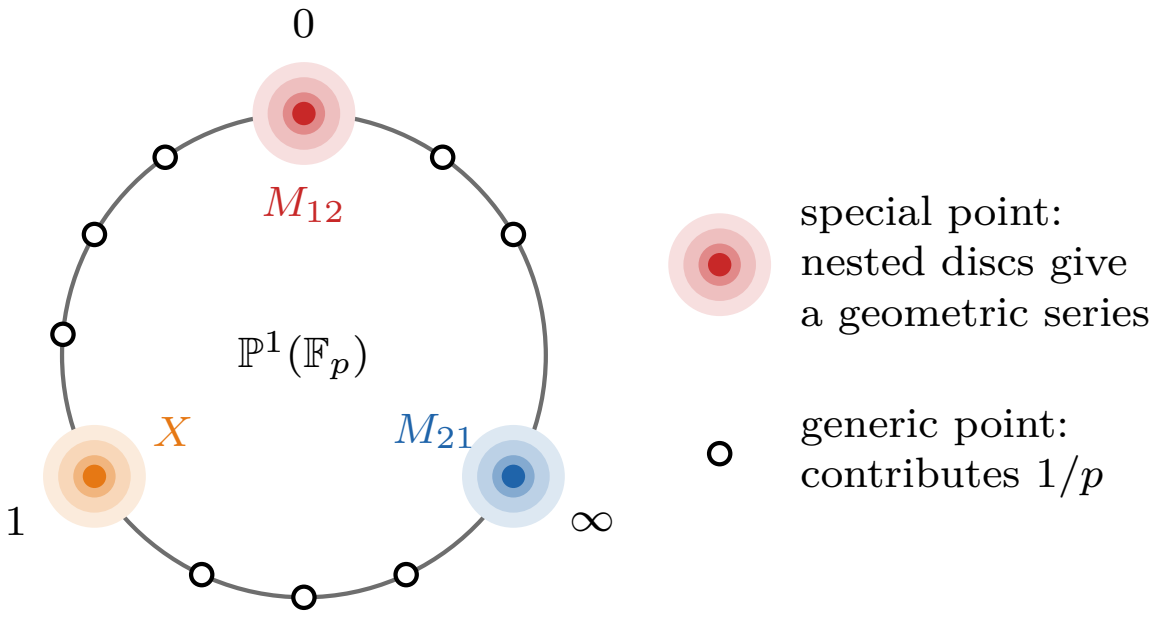
\begin{figure}[t]
\centering
\begin{tikzpicture}[font=\footnotesize]
\draw[thick,cgray] (0,0) circle (1.6);
\foreach \a/\l/\m/\c in {90/{$0$}/{$M_{12}$}/cred,210/{$1$}/{$X$}/corange,330/{$\infty$}/{$M_{21}$}/cblue} {
  \foreach \r/\o in {0.34/15,0.24/30,0.14/55} { \fill[\c!\o] (\a:1.6) circle (\r); }
  \fill[\c] (\a:1.6) circle (2.2pt);
  \node at (\a:2.2) {\l};
  \node[\c] at (\a:1.0) {\m};
}
\foreach \a in {30,55,125,150,175,245,270,295} { \draw[fill=white,thick] (\a:1.6) circle (2pt); }
\node at (0,0) {$\mathbb{P}^1(\mathbb{F}_p)$};
\begin{scope}[shift={(2.75,0.6)}]
\fill[cred!15] (0,0) circle (0.34); \fill[cred!30] (0,0) circle (0.24); \fill[cred!55] (0,0) circle (0.14); \fill[cred] (0,0) circle (2.2pt);
\node[right,align=left] at (0.42,0) {special point:\\ nested discs give\\ a geometric series};
\draw[fill=white,thick] (0,-1.25) circle (2pt);
\node[right,align=left] at (0.42,-1.25) {generic point:\\ contributes $1/p$};
\end{scope}
\end{tikzpicture}
\caption{The points of $\mathbb{P}^1(\Fp)$. The three special points (colored) contribute the fields $M_{12}$, $X$ and $M_{21}$ of Theory B. The $p-2$ generic points (white) contribute the ``classical'' term in \eqref{eq:higgsloc}.}
\label{fig:P1}
\end{figure}

There is also a representation which does not refer to the Coulomb branch. Using the Parseval identity once more, one obtains
\begin{multline}\label{eq:higgsrep}
\text{l.h.s.\ of \eqref{eq:barnes}}=\Big(1-\frac1p\Big)\Gp(a_1+b_1)\,\Gp(a_2+b_2)\\
\times\int_{\Qp}|y|_p^{a_1+b_2-1}\,|1-y|_p^{-\Sigma}\,dy .
\end{multline}
Here the flux sectors do not appear separately, since they are contained in the integration over the units. Reduction modulo $p$ maps $\Qp\cup\{\infty\}$ onto $\mathbb{P}^1(\Fp)$, and the preimage of each point is a residue disc, see Figure~\ref{fig:P1}. Splitting the integral accordingly, one finds
\begin{multline}\label{eq:higgsloc}
\int_{\Qp}|y|_p^{A-1}|1-y|_p^{B-1}dy=\frac{p-2}{p}\\
+\Big(1-\frac1p\Big)\sum_{n\ge1}\big(p^{-nA}+p^{-nB}+p^{-nC}\big),
\end{multline}
with $A=a_1+b_2$, $B=1-\Sigma$, $C=a_2+b_1$ and $A+B+C=1$. The $p-2$ generic points give a ``classical'' term, while the three special points give geometric series whose parameters are those of $M_{12}$, $X$ and $M_{21}$. Summing the series one recovers the right-hand side of \eqref{eq:barnes}. This is reminiscent of the Higgs branch localization on $S^2$, where the partition function is a sum over vacua with vortex contributions.

Like the identity of Li and Zhu, \eqref{eq:barnes} is a non-Archimedean analogue of the first Barnes lemma \cite{Barnes:1908new}. The overall factors $p^{1/2-s}$ of \eqref{eq:pair} and of the vector multiplet also match, which is a check in the spirit of anomaly matching.

If one replaces $\Gp$ by $L_p$, i.e.\ keeps only the bosons, the unramified integral becomes a constant term of a Laurent series,
\begin{equation}\label{eq:hilbert}
\oint\frac{dw}{2\pi iw}\prod_{i=1}^{2}\frac{1}{1-q_iw}\prod_{j=1}^{2}\frac{1}{1-\tilde q_j/w}=\frac{1-q_1q_2\tilde q_1\tilde q_2}{\prod_{i,j}(1-q_i\tilde q_j)},
\end{equation}
with $q_i=p^{-a_i}$ and $\tilde q_j=p^{-b_j}$. The right-hand side is the Hilbert series of the conifold \cite{Benvenuti:2006qr}, and \eqref{eq:hilbert} is the $p$-adic first Barnes lemma of Jepsen and Parikh \cite{Jepsen:2018dqp}, written with the normalized circle measure. Thus the bosonic part of \eqref{eq:barnes} is the classical statement about the mesonic ring, while the fermions and the flux sectors upgrade it to an identity of partition functions. The left-hand side of \eqref{eq:hilbert} also has the form of the zero flux contribution to the topologically twisted index of a three-dimensional $U(1)$ theory \cite{Benini:2015noa}. There the zero flux sector is completed by a sum over magnetic fluxes, while here it is completed by the sum over the ramified characters.

For three flavors and $\Sigma=1$ the partition function at $x=1$ again collapses to a product, now of nine meson contributions,
\begin{multline}\label{eq:nine}
\int d\nu(\tau)\prod_{i=1}^{3}\Gp(a_i+z)\Gp(b_i-z)+\frac{p^2-p-1}{p^3}\\
=\Big(1-\frac1p\Big)\prod_{i,j=1}^{3}\Gp(a_i+b_j),
\end{multline}
where the constant equals $\sum_{f\ge1}n_fp^{-2f}$. We put $A_i=p^{-a_i}$, $B_j=p^{-b_j}$ and $\kappa=p^{-1}$, so that $\prod_iA_iB_i=\kappa$, and introduce the function
\begin{equation}
g(T)=\frac{1-\kappa/T}{1-T},\qquad g(p^{-s})=\Gp(s).
\end{equation}
Then closing the contour reduces \eqref{eq:nine} to the identity
\begin{equation}\label{eq:ninepoly}
\sum_i\prod_j g(A_iB_j)\prod_{k\ne i}g\Big(\frac{A_k}{A_i}\Big)+\kappa(1+\kappa)=\prod_{i,j}g(A_iB_j),
\end{equation}
which we have verified as an identity of rational functions after the balancing substitution. The overall factors again match, since at $\Sigma=1$ both sides carry $p^{3/2}$. In fact, \eqref{eq:nine} is the unramified case of the $p$-adic pentagon identity for characters of $\Qp^\times$, see \cite{Gahramanov:2026stateint}. The factor $\pi(-1)$ there is absorbed here by using $\bar\psi_p$ for the three negative charges, since $\pi(-1)^3=\pi(-1)$. The constant on the left-hand side is the contribution of the ramified characters. An identity of the same shape for the hyperbolic gamma function underlies the star-triangle relation of the Faddeev-Volkov model \cite{Bazhanov:2007mh}. Its $q$-hypergeometric counterpart, written in terms of the tetrahedron index, was obtained in \cite{Gahramanov:2013rda,Gahramanov:2014ona}, and its generalization to the lens partition function on $S_b^3/\mathbb{Z}_r$ was considered in \cite{Bozkurt:2020gyy}. For generic $\Sigma$ there is no such collapse.

The identity \eqref{eq:barnes} also clarifies the relation to the one-dimensional theory. Let $\Omega_A^{\rm JK}$ and $\Omega_B$ be the $\mathcal{N}=4$ partition functions of the two theories with the normalizations of \cite{Hori:2014tda}. With the residue orientation of \eqref{eq:higgs}, the abelian vector factor is $(\mathfrak y-\mathfrak y^{-1})^{-1}$. At $\mathfrak y=\sqrt p$ set $D=p^{3/2-\Sigma}/(1-p^{-1})$. Restoring the four matter factors and the vector factor on side A, and the five matter factors on side B, gives
\[
\Omega_A^{\rm JK}=D\,\Omega^{\rm JK},\qquad
\Omega_B=D\,Z(1).
\]
Indeed the five parameters sum to $1+\Sigma$ and the factor $1-p^{-1}$ in \eqref{eq:barnes} is removed on side B. Therefore the difference $\Omega_B-\Omega_A^{\rm JK}$ equals $D A_2$ by \eqref{eq:AN}, and one finds
\begin{equation}\label{eq:index1d}
\Omega_B-\Omega_A^{\rm JK}=\frac{\mathfrak{y}\,(1-R)}{1-\mathfrak{y}^2R},
\end{equation}
where $R=r=p^{\Sigma-2}$ is the value of the reduced matter product $M$ at infinity. Since both sides are rational functions, \eqref{eq:index1d} holds for an arbitrary fugacity $\mathfrak y$. Thus the $\mathcal{N}=4$ partition functions of the two theories do not coincide, as expected for noncompact moduli spaces \cite{Lee:2016dbm}, and the flux sectors are the $p$-adic form of the contribution of the asymptotic region of the Coulomb branch, which exists for any fugacity. At $\mathfrak y^2=p$ one has $(1-R)/(1-pR)=\sum_{m\ge0}\varphi(p^m)R^m$, i.e.\ a sum over the characters of $\Zp^\times$.

\section{Coulomb gas and the complex counterpart}\label{sec:coulombgas}

The one-flavor partition function with parameters $a_k$ and $b_k$ is
\begin{equation}\label{eq:oneflavor}
Z^{(k)}(x)=\Big(1-\frac1p\Big)\Gp(\lambda_k)\,|x|_p^{a_k}\,|1-x|_p^{-\lambda_k},
\end{equation}
where $\lambda_k=a_k+b_k$. Since the Coulomb branch integral is a Mellin inversion, the $N$-flavor partition function is the multiplicative convolution of these, and for two flavors
\begin{multline}\label{eq:coulombgas}
Z(x)=\Big(1-\frac1p\Big)\Gp(\lambda_1)\,\Gp(\lambda_2)\,|x|_p^{a_2}\\
\times\int_{\Qp}|y|_p^{\,\alpha-1}\,|1-y|_p^{-\lambda_1}\,|y-x|_p^{-\lambda_2}\,dy,
\end{multline}
with $\alpha=a_1-a_2+\lambda_2$. The integrand is a product of powers of distances between points of $\mathbb{P}^1(\Qp)$, the boundary of the Bruhat-Tits tree. Integrals of this type are correlation functions of vertex operators of a free field on the tree, which underlie the amplitudes of $p$-adic strings \cite{Zabrodin:1988ep,Melzer:1988he,Gubser:2016guj}. Thus \eqref{eq:coulombgas} is a $p$-adic Coulomb gas correlator with one screening operator, in which $x$ becomes the position of a vertex operator and the theta angle describes its position on the unit sphere. This gives a physical system which produces the partition functions, although supersymmetry is not manifest. For $F=\mathbb{C}$ the analogous statement relates $S^2$ partition functions to Toda correlation functions \cite{Gomis:2014eya}.

The local field picture suggests that, as $S^2=\mathbb{P}^1(\mathbb{C})$, the boundary $\mathbb{P}^1(\Qp)$ of the tree may serve as the spacetime of the $p$-adic theory, with the flux sectors labeling line bundles on it. These correspond to the principal series representations of $GL_2(\Qp)$ induced from $\omega|\cdot|_p^s$ and the trivial character. Their restriction to $GL_2(\Zp)$ is a sum of types of level $n\ge f$, which play the role of spherical harmonics \cite{Casselman:1973restriction,Bushnell:2006llc}. One finds that the singular values of the standard intertwining operator on the types of level $n\ge\max(f,1)$ are
\begin{equation}\label{eq:P1ram}
\sigma_n=\big|\Gp\big(\omega^{-1}|\cdot|_p^{s}\big)\big|\,p^{-ns},
\end{equation}
i.e.\ the Tate gamma factor of the flux sector controls the whole spectrum on the line bundle. However, the regularized number of modes vanishes in every sector, and the gamma factor drops out of the regularized determinant. Thus on $\mathbb{P}^1(\Qp)$ the gamma factors appear as the data of a single mode rather than as determinants.

\begin{figure}[t]
\centering
\begin{tikzpicture}
\begin{axis}[width=\columnwidth,height=5.6cm,xmin=0,xmax=10.4,ymin=0.95,ymax=1.2,
  xlabel={$-\log_p|1-x|_F$},ylabel={$R_F(x)$},
  tick label style={font=\footnotesize},label style={font=\small},
  grid=major,grid style={cgray!18},every axis plot/.append style={line width=1.1pt},
  legend style={font=\footnotesize,draw=none,fill=white,fill opacity=0.85,text opacity=1},legend cell align=left,legend pos=north east]
\addplot[cblue,thick] coordinates {(0.5,1.1841) (1,1.0716) (1.5,1.0248) (2,1.0015) (2.5,0.9892) (3,0.9829) (3.5,0.9801) (4,0.9792) (4.5,0.9796) (5,0.9806) (5.5,0.9820) (6,0.9836) (6.5,0.9852) (7,0.9868) (7.5,0.9883) (8,0.9897) (8.5,0.9910) (9,0.9922) (9.5,0.9932) (10,0.9941)};
\addlegendentry{$F=\mathbb{C}$, $x<1$}
\addplot[cgreen,thick,dashed] coordinates {(0.5,0.9767) (1,0.9857) (1.5,0.9916) (2,0.9953) (2.5,0.9975) (3,0.9987) (3.5,0.9994) (4,0.9997) (4.5,0.9999) (5,1.0000) (5.5,1.0000) (6,1.0000) (6.5,1.0000) (7,1.0000) (7.5,1.0000) (8,1.0000) (8.5,1.0000) (9,1.0000) (9.5,1.0000) (10,1.0000)};
\addlegendentry{$F=\mathbb{C}$, $1-x\in i\mathbb{R}_{>0}$}
\addplot[corange,thick,dash dot] coordinates {(0.5,0.9920) (1,1.0030) (1.5,1.0111) (2,1.0166) (2.5,1.0200) (3,1.0217) (3.5,1.0223) (4,1.0219) (4.5,1.0210) (5,1.0196) (5.5,1.0181) (6,1.0164) (6.5,1.0148) (7,1.0132) (7.5,1.0116) (8,1.0103) (8.5,1.0090) (9,1.0078) (9.5,1.0068) (10,1.0059)};
\addlegendentry{$F=\mathbb{C}$, $x>1$}
\addplot[only marks,mark=*,mark size=2.2pt,cred] coordinates {(0,1.0000) (1,1.0000) (2,1.0000) (3,1.0000) (4,1.0000) (5,1.0000) (6,1.0000) (7,1.0000) (8,1.0000)};
\addlegendentry{$F=\Qp$, $x=1+p^k$}
\end{axis}
\end{tikzpicture}
\caption{The ratio $R_F(x)=\big(Z_F(x)-Z_F(1)\big)\big/\big(c_F\Gamma_F(\Sigma-1)\,|1-x|_F^{1-\Sigma}\big)$ for two flavors with $p=3$, $(a_1,a_2)=(0.13,0.21)$ and $(b_1,b_2)=(0.27,0.19)$, i.e.\ $\Sigma=0.8$. Over $\Qp$ the ratio equals one exactly, while over $\mathbb{C}$ it tends to one only asymptotically, because of the nontrivial conformal blocks in \eqref{eq:singularC}.}
\label{fig:singular}
\end{figure}
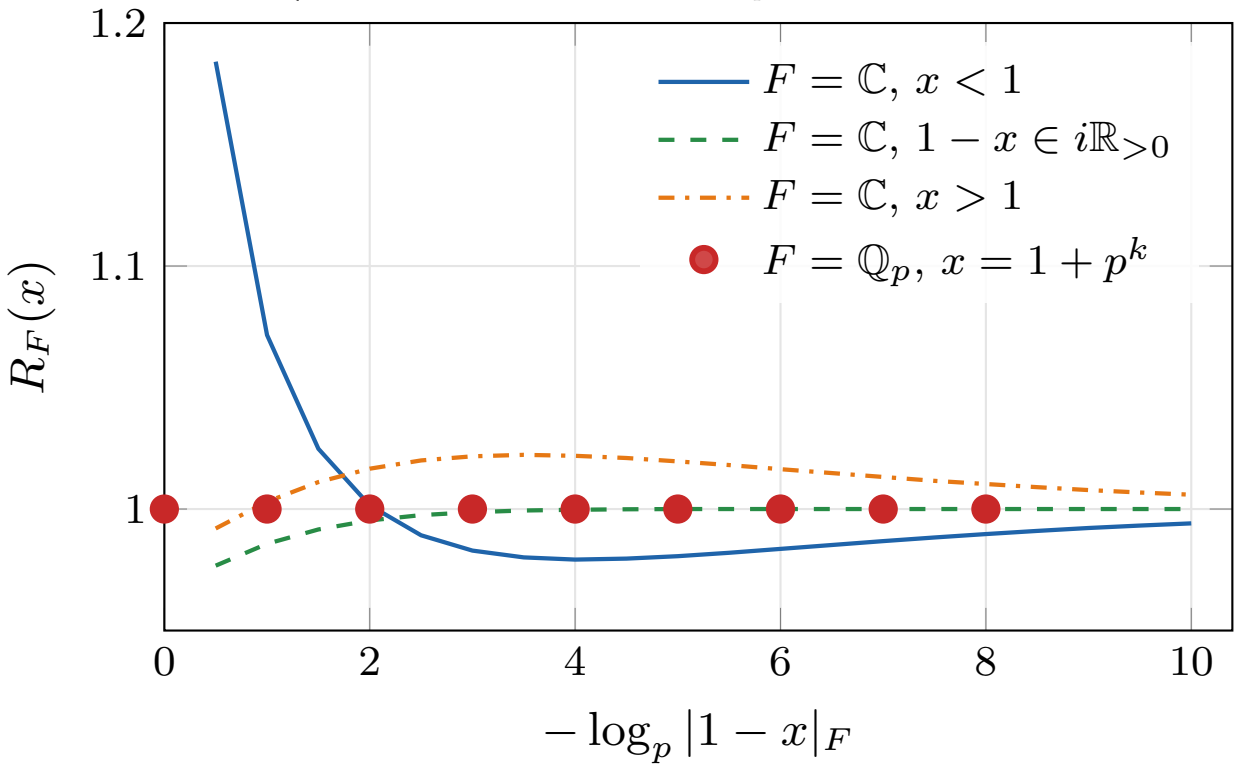

Since the derivation uses only the local beta integral, \eqref{eq:coulombgas} holds for every local field, with $\Gamma_F$ and $|\cdot|_F$ in place of $\Gp$ and $|\cdot|_p$, and with the constant $1-\frac1p$ replaced by a normalization constant $c_F$, so that $c_{\Qp}=1-\frac1p$. This gives the exact complex counterpart of \eqref{eq:singular} for $N=2$. With $|z|_{\mathbb{C}}=|z|^2$, $\Gamma_{\mathbb{C}}(s)=\Gamma(s)/\Gamma(1-s)$ and the measure $d^2y/\pi$, the integral is of Dotsenko-Fateev type \cite{Dotsenko:1984nm}, and its decomposition into conformal blocks around $x=1$ gives
\begin{multline}\label{eq:singularC}
Z_{\mathbb{C}}(x)=|x|_{\mathbb{C}}^{a_2}\Big[Z_{\mathbb{C}}(1)\,\big|F_0(1-x)\big|^2\\
+c_{\mathbb{C}}\,\Gamma_{\mathbb{C}}(\Sigma-1)\,|1-x|_{\mathbb{C}}^{1-\Sigma}\,\big|F_1(1-x)\big|^2\Big],
\end{multline}
where
\begin{equation}
\begin{aligned}
F_0(z)&={}_2F_1(\lambda_2,\Sigma-\alpha;\Sigma;z),\\
F_1(z)&={}_2F_1(1-\alpha,1-\lambda_1;2-\Sigma;z).
\end{aligned}
\end{equation}
Over $\Qp$, \eqref{eq:singular} with $N=2$ is the same formula with $F_0=F_1=1$. Thus the exponents and the coefficient $c_F\Gamma_F(1+\Sigma-N)$ of the singular term are the same for both fields, and the only difference is that the $p$-adic conformal blocks are trivial. The reason is the ultrametric inequality. For $|y-1|_p>|1-x|_p$ one has $|y-x|_p=|y-1|_p$ exactly, while inside the disc $|y-1|_p\le|1-x|_p$ one has $|y|_p=1$. Therefore the integral splits exactly into its value at $x=1$ and a rescaled beta integral, and the reflection formula gives for the coefficient of the singular term
\begin{equation}
\prod_{k=1}^{2}\Gamma_F(\lambda_k)\Gamma_F(1-\lambda_k)\;\Gamma_F(\Sigma-1)=\Gamma_F(\Sigma-1).
\end{equation}
Over $\mathbb{C}$ the same splitting holds only up to corrections, which sum up to $F_0$ and $F_1$. This agrees with the absence of descendants in $p$-adic conformal field theory \cite{Melzer:1988he,Gubser:2016guj}. Moreover, over $\mathbb{C}$ logarithms appear whenever $1-\Sigma\in\mathbb{Z}_{\ge0}$, while over $\Qp$ only at $\Sigma=1$. The two cases are compared in Figure~\ref{fig:singular}. We have checked \eqref{eq:singularC} against a direct numerical evaluation to twelve digits, and \eqref{eq:singular}, \eqref{eq:log} against an exact evaluation of \eqref{eq:coulombgas}.

\section{Nonabelian theories}\label{sec:nonabelian}

The local field picture also tells us how to include the vector multiplet of a $U(n)$ gauge theory. On $S^2$ its one-loop determinant \cite{Benini:2012ui,Doroud:2012xw} is, up to elementary factors, the inverse product of the gamma factors of the roots $\alpha$,
\begin{equation}
\prod_{a<b}\Big(\frac{m_{ab}^2}{4}+\sigma_{ab}^2\Big)\simeq\prod_{\alpha>0}\frac{1}{\Gamma_{\mathbb{C}}(\chi^{\alpha})\,\Gamma_{\mathbb{C}}(\chi^{-\alpha})},
\end{equation}
which also has the form of the Plancherel density of the principal series of $GL_n(F)$. Therefore we propose to define the $p$-adic $U(n)$ partition function by inserting
\begin{equation}\label{eq:vecgen}
\prod_{c<d}\frac{1}{\Gamma_{p,\psi_p}(\chi_c\chi_d^{-1})\,\Gamma_{p,\bar\psi_p}(\chi_d\chi_c^{-1})}
\end{equation}
into the $n$-fold version of \eqref{eq:Zx}, with the Weyl factor $1/n!$. Here the second subscript indicates the additive character with respect to which the gamma factor is defined, so that opposite roots use conjugate additive characters, as in \eqref{eq:Zx}. For a ramified quotient $\omega|\cdot|_p^z$ of conductor $p^f$ the normalized Gauss sums are complex conjugates, so the product in the denominator is $p^{f(z-1/2)}p^{f(-z-1/2)}=p^{-f}$. Using the same additive character for both roots would introduce $\omega(-1)$. We stress that this is a proposal based on the local field picture, and not the result of a localization computation. For unramified roots the vector multiplet contributes
\begin{equation}\label{eq:vecp}
\frac{1}{\Gp(z)\,\Gp(-z)}=\frac{(1-p^{-z})(1-p^{z})}{(1-p^{z-1})(1-p^{-z-1})},\qquad z=z_c-z_d,
\end{equation}
while a root of conductor $p^f$ contributes $p^f$. In contrast to $S^2$, \eqref{eq:vecp} is not a polynomial, and it has poles at $z=\pm1$.

For $|x|_p\neq1$ only the fully unramified sector contributes. For $n=2$ the poles of the matter fields give the usual Higgs vacua, while the poles of \eqref{eq:vecp} produce configurations in which both colors are attached to the same flavor with a relative shift by one unit. For $|x|_p<1$ we find
\begin{widetext}
\begin{equation}\label{eq:U2higgs}
\begin{aligned}
Z_{U(2)}(x)=\Big(1-\frac1p\Big)^2\Big[&\sum_{i<k}|x|_p^{a_i+a_k}\prod_{l\in\{i,k\}}\Big(\prod_j\Gp(a_l+b_j)\prod_{m\neq i,k}\Gp(a_m-a_l)\Big)\\
+&\sum_i|x|_p^{2a_i+1}\prod_j\Gp(a_i+b_j)\,\Gp(a_i+1+b_j)\prod_{m\neq i}\Gp(a_m-a_i)\,\Gp(a_m-a_i-1)\Big].
\end{aligned}
\end{equation}
\end{widetext}
The second line is the contribution of a Higgs vacuum in which the second color is attached to a ``virtual flavor'' with parameter $a_i+1$. On $S^2$ the vortex corrections come from the infinite towers of poles of the Euler gamma functions. Over $\Qp$ these towers are absent, and for $U(1)$ the vortex series is trivial, while for $U(2)$ the poles of the vector multiplet produce exactly one additional level. Thus the $p$-adic vortex series of the $U(2)$ theory is truncated after the first level.

\section{Concluding remarks}

In this paper we have studied the $\Qp$-version of the $S^2$ partition function, built from the Tate gamma function as the one-loop determinant of an $\mathcal{N}=4$ chiral multiplet at $\mathfrak y=\sqrt p$. It is exactly solvable and differs from its complex counterpart in a controlled way. Our main results can be summarized as follows.
\begin{itemize}
\item The Tate gamma function $\Gp(s)=(1-p^{s-1})/(1-p^{-s})$ is, up to a vacuum energy factor, the one-loop determinant of a chiral multiplet of $\mathcal{N}=4$ supersymmetric quantum mechanics at refinement $\mathfrak y=\sqrt p$ on a circle of length $\ln p$ with periodic fermions. We derived this in Section~\ref{sec:chiral} by an explicit localization computation, without any zeta regularization.
\item For a $U(1)$ gauge theory the Fayet-Iliopoulos-type parameter $x$ takes values in $\Qp^\times$. The Coulomb branch becomes a circle of holonomies together with a discrete set of flux sectors, given by the ramified characters of $\Qp^\times$. The flux sectors are Fourier dual to the theta angle, which is the unit part of $x$, and the partition function is defined by a Landau-Ginzburg integral with $\Qp$-valued fields (Section~\ref{sec:gauge}).
\item This combination of one-dimensional and two-dimensional features has a simple origin. Our partition function is the $\Qp$-version of a construction whose $\mathbb{C}$-version is the $S^2$ partition function of two-dimensional $\mathcal{N}=(2,2)$ gauge theories.
\item For $N$ flavors of each charge we computed the partition function exactly (Section~\ref{sec:genN}), at $x=1$ for $\operatorname{Re}\Sigma<N-1$. For $|x|_p\neq1$ it is a sum over Higgs vacua without vortex corrections. At depth zero on the unit sphere (for odd $p$) it coincides with the reduced Jeffrey-Kirwan residue, while the contribution of infinity of the Coulomb branch is switched on level by level as $x$ approaches $1$. On the whole unit sphere the partition function has an exact two-term expansion around the singular point $x=1$, which consists of its value at $x=1$ and a single power of $|1-x|_p$. At the balanced value $\Sigma=N-1$ the singular term becomes a logarithm of $|1-x|_p$, although there is no monodromy.
\item For two flavors at $x=1$ the partition function coincides with that of a Wess-Zumino model with four mesons and a singlet with $W=X\det M$. This is the local Barnes identity of Li and Zhu \cite{Li:1983Barnes,Zhu:2019local}, which thus acquires a Wess-Zumino interpretation (Section~\ref{sec:duality}). The Wess-Zumino model has an additional classical singlet branch, so that this is an equality of partition functions rather than a full duality.
\item The partition functions are Coulomb gas correlators of a free field on the Bruhat-Tits tree, i.e.\ correlation functions of the type which give the amplitudes of $p$-adic strings. This provides a physical system producing them, although without manifest supersymmetry. For two flavors the same representation gives the exact complex counterpart of the singular expansion (Section~\ref{sec:coulombgas}). The exponents and the coefficient of the singular term coincide, while over $\Qp$ the conformal blocks are trivial. Moreover, on the boundary $\mathbb{P}^1(\Qp)$ of the tree the Tate gamma factors of the flux sectors control the spectra of the intertwining operators on the corresponding line bundles, although they drop out of the regularized determinants.
\end{itemize}

The main open problem is to derive the Landau-Ginzburg kernel, and hence the flux sectors, from a gauge theory path integral. In this paper the unramified one-loop factors follow from localization, while their extension to the ramified sectors is fixed by the mirror description. A Lagrangian derivation would also put the nonabelian proposal \eqref{eq:vecgen} on a firmer basis.

\begin{acknowledgments}
Some of the ideas presented here were discussed at the conference ``Fields and Strings 2026'' at the Steklov Mathematical Institute (Moscow, December 2026). We would like to thank all the organizers, especially Dmitri Bykov and Edvard Musaev. The work of Ilmar Gahramanov is supported by the Istanbul Integrability and Stringy Topics Initiative (\href{https://istringy.org}{istringy.org}). Anthropic's Claude and OpenAI's ChatGPT assisted the authors with the analytic computations and numerical tests, as well as with writing and editing the manuscript. This work was also supported in part by access to Anthropic's Claude models provided through the Claude Team plan for scientists program.
\end{acknowledgments}

\appendix

\section{\texorpdfstring{$p$}{p}-adic numbers in a nutshell}\label{sec:numbers}

In this appendix, we briefly review the definition of $p$-adic numbers. The interested reader is referred to \cite{Vladimirov:1994wi,Brekke:1993gf} for more details.

\subsection{The \texorpdfstring{$p$}{p}-adic absolute value}

Let $p$ be a prime number. Every nonzero rational number can be written uniquely in the form $x=p^{n}\,a/b$, where $n\in\mathbb{Z}$ and $a,b$ are relatively prime integers prime to $p$, with $b>0$. The integer $n=v_p(x)$ is called the $p$-adic valuation of $x$. The $p$-adic absolute value is defined as
\begin{equation}
|x|_p=p^{-v_p(x)},\qquad |0|_p=0.
\end{equation}
For example, one has $|12|_3=1/3$, $|1/9|_3=9$ and $|5|_3=1$. In other words, a number is $p$-adically small if it is divisible by a large power of $p$.

The $p$-adic absolute value satisfies the so-called strong triangle inequality
\begin{equation}\label{eq:ultra}
|x+y|_p\le\max\big(|x|_p,|y|_p\big),
\end{equation}
which is much stronger than the usual one. An absolute value with this property is called non-Archimedean, or ultrametric.\footnote{By Ostrowski's theorem, every nontrivial absolute value on $\mathbb{Q}$ is equivalent either to the usual one or to $|\cdot|_p$ for some prime $p$, see e.g.\ \cite{Vladimirov:1994wi}.}

The field of $p$-adic numbers $\Qp$ is the completion of $\mathbb{Q}$ with respect to $|\cdot|_p$, in the same way as the field $\mathbb{R}$ is the completion with respect to the usual absolute value. One can show that every nonzero $x\in\Qp$ has a unique expansion of the following form
\begin{equation}
x=\sum_{k=n}^{\infty}x_k\,p^{k},\qquad x_k\in\{0,1,\dots,p-1\},\quad x_n\neq0,
\end{equation}
which converges since $|p^k|_p\to0$. Then one has $|x|_p=p^{-n}$. We will also need the fractional part of $x$, namely $\{x\}_p=\sum_{k<0}x_kp^k\in\mathbb{Q}$.

\subsection{Balls, trees and the geometry of \texorpdfstring{$\Qp$}{Qp}}

The closed unit ball $\Zp=\{x\in\Qp:\ |x|_p\le1\}$ is a ring, called the ring of $p$-adic integers. It contains the ideal $p\Zp$, and the quotient $\Zp/p\Zp$ is the finite field $\Fp$ with $p$ elements. The group of units is $\Zp^\times=\{x:\ |x|_p=1\}$, and one has the decomposition
\begin{equation}
\Qp^\times\simeq p^{\mathbb{Z}}\times\Zp^\times .
\end{equation}

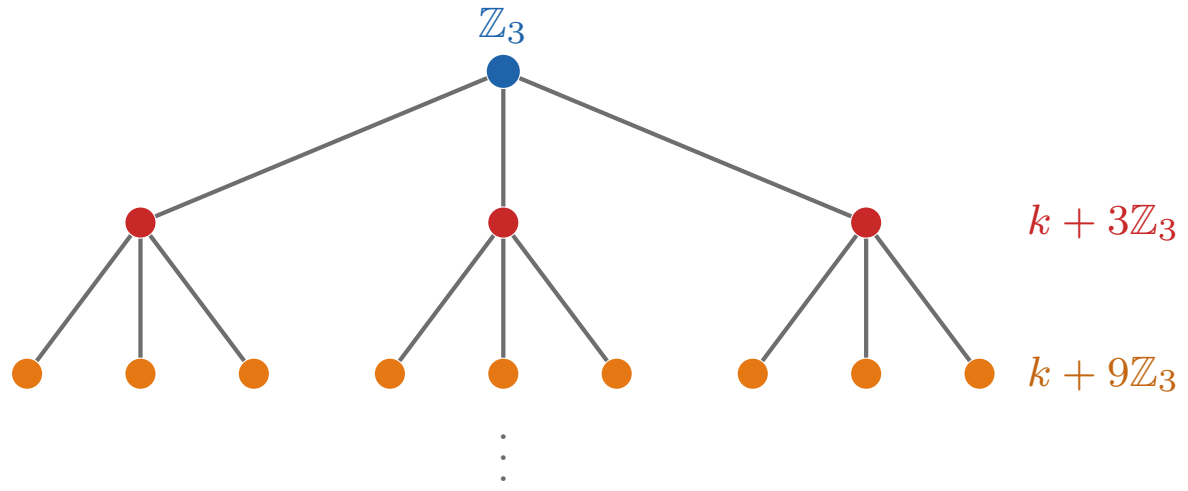
\begin{figure}[t]
\centering
\begin{tikzpicture}[font=\footnotesize,level distance=10mm,
  level 1/.style={sibling distance=24mm},
  level 2/.style={sibling distance=7.5mm},
  every child node/.style={circle,inner sep=2pt},
  edge from parent/.style={draw,thick,cgray}]
\node[circle,inner sep=2.2pt,fill=cblue] (root) {}
  child {node[fill=cred] {} child {node[fill=corange] {}} child {node[fill=corange] {}} child {node[fill=corange] {}}}
  child {node[fill=cred] {} child {node[fill=corange] {}} child {node[fill=corange] {}} child {node[fill=corange] {}}}
  child {node[fill=cred] {} child {node[fill=corange] {}} child {node[fill=corange] {}} child {node[fill=corange] {}}};
\node[cblue,above=2pt] at (root) {$\mathbb{Z}_3$};
\node[cred,right] at (3.35,-1.0) {$k+3\mathbb{Z}_3$};
\node[corange!85!black,right] at (3.35,-2.0) {$k+9\mathbb{Z}_3$};
\node[cgray] at (0,-2.45) {$\vdots$};
\end{tikzpicture}
\caption{The first levels of the tree of balls in $\mathbb{Z}_3$. The root is $\mathbb{Z}_3$, the vertices at the first level are the balls $k+3\mathbb{Z}_3$ with $k=0,1,2$, and the vertices at the second level are the balls $k+9\mathbb{Z}_3$. Each ball of radius $3^{-n}$ splits into three balls of radius $3^{-n-1}$.}
\label{fig:tree}
\end{figure}

The inequality \eqref{eq:ultra} leads to a rather unusual geometry. Every point of a ball is its center. Two balls are either disjoint or one of them contains the other. Each ball of radius $p^{-n}$ is a disjoint union of exactly $p$ balls of radius $p^{-n-1}$. In other words, the balls in $\Zp$ form an infinite rooted tree in which every vertex has $p$ children. For $p=3$ the first levels of this tree are shown in Figure~\ref{fig:tree}. This tree is a part of the so-called Bruhat-Tits tree, which plays the role of the bulk in $p$-adic holography \cite{Gubser:2016guj}.

As a consequence, the space $\Qp$ is totally disconnected, and the natural class of ``smooth'' functions consists of locally constant functions. A function $f:\Qp\to\mathbb{C}$ is called a Schwartz-Bruhat function if it is locally constant and has compact support. The simplest example is the characteristic function $\mathbf{1}_{\Zp}$ of the unit ball.

Note that there is no useful notion of derivative for complex-valued functions on $\Qp$. Indeed, a locally constant function has zero derivative wherever the derivative makes sense.

\section{Analysis over \texorpdfstring{$\Qp$}{Qp}}\label{sec:analysis}

Here we briefly outline some basic ingredients of $p$-adic analysis which we use in the main text. More details on the subject can be found in \cite{Vladimirov:1994wi,Tate:1950thesis}.

\subsection{Haar measure and integration}

Since $\Qp$ is a locally compact abelian group, there is a translation invariant measure $dx$ on it, unique up to normalization.\footnote{Throughout this paper we use the normalization $\mathrm{vol}(\Zp)=1$.} The ball $a+p^n\Zp$ has volume $p^{-n}$, and one has $d(ax)=|a|_p\,dx$.

Integrals are usually computed by splitting the domain into shells. The shell $\{x:\ |x|_p=p^{-n}\}=p^n\Zp^\times$ has volume $p^{-n}(1-p^{-1})$. For instance, one finds
\begin{equation}\label{eq:zetaint}
\begin{aligned}
\int_{\Zp}|x|_p^{s}\,dx&=\sum_{n\ge0}\Big(1-\frac1p\Big)p^{-n}p^{-ns}\\
&=\frac{1-p^{-1}}{1-p^{-1-s}},\qquad\mathrm{Re}\,s>-1.
\end{aligned}
\end{equation}
Note that the answer is a rational function of $p^{-s}$. This is a general feature of $p$-adic integrals of algebraic functions, as shown by Igusa and Denef \cite{Igusa:2000local,Denef:1991report}.

We will also need the multiplicative Haar measure $d^\times x=(1-p^{-1})^{-1}dx/|x|_p$ on $\Qp^\times$, normalized by $\mathrm{vol}(\Zp^\times)=1$. Then one obtains
\begin{equation}
L_p(s)=\int_{\Zp\setminus\{0\}}|x|_p^{s}\,d^\times x=\frac{1}{1-p^{-s}},
\end{equation}
which is precisely the Euler factor of the Riemann zeta function at the prime $p$. In terms of these factors the Tate gamma function \eqref{eq:Gpmain} takes the form \cite{Tate:1950thesis}
\begin{equation}\label{eq:Gp}
\Gp(s)=\frac{L_p(s)}{L_p(1-s)}=\frac{1-p^{s-1}}{1-p^{-s}},
\end{equation}
and it is also known as the $p$-adic gamma function.\footnote{It is also called the Gelfand-Graev gamma function \cite{Gelfand:1969rep}, and it should not be confused with the $\Qp$-valued $p$-adic gamma function of Morita.} It satisfies the reflection formula $\Gp(s)\Gp(1-s)=1$, which contains no trigonometric factor. A few simple properties of this function may be useful for intuition.
\begin{itemize}
\item $\Gp(s)$ is periodic in the imaginary direction with period $2\pi i/\ln p$. This is the reason why the Coulomb branch variable $\tau$ lives on a circle.
\item $\Gp(s)$ has simple poles at $s\in\frac{2\pi i}{\ln p}\mathbb{Z}$ and simple zeros at $s\in1+\frac{2\pi i}{\ln p}\mathbb{Z}$. Thus in the fundamental domain there is one pole and one zero, unlike the Euler gamma function, which has infinitely many poles.
\item For real $0<s<1$ the function is positive, and $\Gp(1/2)=1$.
\end{itemize}

\subsection{Additive characters and the Fourier transform}

Let us introduce the function
\begin{equation}
\psi_p(x)=\exp\big(2\pi i\{x\}_p\big).
\end{equation}
It is an additive character of $\Qp$, i.e.\ $\psi_p(x+y)=\psi_p(x)\psi_p(y)$. It is trivial on $\Zp$ and nontrivial on $p^{-1}\Zp$. One can show that every continuous additive character has the form $x\mapsto\psi_p(kx)$ for a unique $k\in\Qp$. The Fourier transform of a Schwartz-Bruhat function is defined as
\begin{equation}
\hat f(k)=\int_{\Qp}f(x)\,\psi_p(kx)\,dx .
\end{equation}
The key example for our purposes is
\begin{equation}\label{eq:selfdual}
\widehat{\mathbf{1}_{\Zp}}=\mathbf{1}_{\Zp}.
\end{equation}
Indeed, for $|k|_p\le1$ the character is trivial on $\Zp$. For $|k|_p>1$ it is a nontrivial character of the compact group $\Zp$, and its integral vanishes. Thus the function $\mathbf{1}_{\Zp}$ plays the role of the Gaussian $e^{-\pi x^2}$, which is also its own Fourier transform.

\subsection{Multiplicative characters and the Parseval identity}\label{sec:characters}

Finally, we recall some facts about the multiplicative characters, which play the role of the Coulomb branch in the main text. Every quasi-character of $\Qp^\times$ has the form \eqref{eq:qchar}, where $\omega$ is a character of $\Zp^\times$. The conductor of $\omega$ is $p^f$, where $f$ is the smallest integer such that $\omega$ is trivial on $U^f$, where $U^0=\Zp^\times$ and $U^f=1+p^f\Zp$ for $f\ge1$. The number of characters with conductor exactly $p^f$ is
\begin{equation}\label{eq:nf}
n_0=1,\qquad n_1=p-2,\qquad n_f=(p-1)^2p^{f-2}\quad(f\ge2).
\end{equation}
The Mellin transform of a function $F$ on $\Qp^\times$ is defined as $M_F(\chi)=\int F(x)\chi(x)\,d^\times x$, and the Parseval identity takes the form
\begin{equation}\label{eq:parseval}
\begin{aligned}
&\int_{\Qp^\times}F(x)G(x)\chi_0(x)\,d^\times x\\
&\quad=\sum_{\omega}\int M_F(\omega|\cdot|^z)\,M_G(\omega^{-1}|\cdot|^{-z}\chi_0)\,d\nu(\tau),
\end{aligned}
\end{equation}
where the sum runs over all characters of $\Zp^\times$.

\bibliographystyle{apsrev4-2}
\bibliography{references}

\end{document}